\documentclass[aps,prx,reprint,amsmath,amssymb,longbibliography,superscriptaddress]{revtex4-2}
\usepackage[T1]{fontenc}

\usepackage{lmodern}
\usepackage{microtype}
\usepackage{amsmath,amssymb,amsthm}
\usepackage{xcolor}
\usepackage[normalem]{ulem}
\definecolor{linkblue}{RGB}{29,67,112}
\usepackage[colorlinks=true,linkcolor=linkblue,citecolor=linkblue,urlcolor=linkblue,linktoc=all,bookmarksopen=true,bookmarksnumbered=true]{hyperref}
\hypersetup{pdftitle={Single-shot QEC under general local circuit noise}}
\newcommand{\id}{\operatorname{id}}
\newcommand{\Tr}{\operatorname{Tr}}
\newcommand{\Ad}{\operatorname{Ad}}
\newcommand{\supp}{\operatorname{supp}}
\newcommand{\im}{\operatorname{im}}

\newcommand{\Span}{\operatorname{span}}
\newcommand{\F}{\mathbb F}
\newcommand{\cH}{\mathcal H}
\newcommand{\cL}{\mathcal L}
\newcommand{\cA}{\mathcal A}

\newcommand{\norm}[1]{\left\lVert #1\right\rVert}
\newcommand{\abs}[1]{\left\lvert #1\right\rvert}
\newcommand{\red}[1]{\abs{#1}_{R}}

\newcommand{\ket}[1]{|#1\rangle}
\newtheorem{theorem}{Theorem}

\newtheorem{lemma}[theorem]{Lemma}
\newtheorem{proposition}[theorem]{Proposition}

\theoremstyle{definition}

\begin{document}
\title{Fault-tolerant single-shot quantum error correction under general local circuit noise}

\author{Yuanchen Zhao}
\thanks{These authors contributed equally to this work.}
\affiliation{State Key Laboratory of Low Dimensional Quantum Physics, Department of Physics, Tsinghua University, Beijing 100084, China}

\author{Zhengyi Han}
\thanks{These authors contributed equally to this work.}
\affiliation{Yau Mathematical Sciences Center, Tsinghua University, Beijing 100084, China}

\author{Zi-Wen Liu}
\email{zwliu0@tsinghua.edu.cn}
\affiliation{Yau Mathematical Sciences Center, Tsinghua University, Beijing 100084, China}

\date{\today}

\begin{abstract}
Single-shot quantum error correction (QEC) {enables reliable error suppression from a single round of noisy syndrome measurements per cycle, substantially reducing time overhead.}
Existing theoretical analyses of single-shot QEC {have focused primarily on phenomenological stochastic noise models}. Here we establish single-shot thresholds under circuit-level general channel noise, where every elementary operation in the syndrome extraction and correction circuit is subject to {arbitrary} local CPTP channel noise.
This setting accounts for circuit-level fault propagation, correlated data and readout errors, and coherent or non-Pauli errors across gates and measurements.
We prove that any qLDPC code family {with} linear confinement admits a positive sustainable threshold{, independent of the number of correction cycles,} below which the logical error is exponentially suppressed in the confinement scale and code distance.
{Beyond this general guarantee, we establish positive sustainable thresholds with exponential suppression in the code distance for quantum expander, quantum Tanner, and asymptotically good quantum locally testable codes, using efficient local decoders with linear sequential and constant parallel runtime per cycle.}
{Our results rigorously demonstrate general fault tolerance of single-shot QEC, laying the foundation for low-overhead quantum computing on realistic hardware.}
\end{abstract}

\maketitle

\section{Introduction}
\label{sec:introduction}

{Realizing large-scale, reliable quantum computation requires fault tolerance, which relies on quantum error correction (QEC) to suppress physical noise~\cite{Shor1995,Steane1996,CalderbankShor1996,KnillLaflamme1997}. The standard QEC procedure measures stabilizers to extract an error syndrome and uses a classical decoding algorithm to determine a recovery operation.}
However, realistic syndrome measurements are imperfect. Conventionally, measurement noise is tackled by {repeating syndrome measurements over multiple rounds to gather sufficient information for reliable decoding~\cite{Shor1996,Dennis2002,WangEtAl2003,FowlerEtAl2012,Gottesman2014}, which incurs a substantial time overhead for fault-tolerant quantum computation.}

{This overhead can be circumvented by single-shot QEC~\cite{Bombin2015}, where appropriate code properties allow a single round of noisy syndrome measurements to suppress data errors while keeping residual errors correctable in subsequent cycles.}
Previous work has identified both concrete code families and general structural conditions enabling single-shot decoding~\cite{Bombin2015,BrownEtAl2016,Bombin2016,FawziGrospellierLeverrier2018,Campbell2019,Quintavalle2020,BreuckmannLonde2022,KubicaVasmer2022,HiggottBreuckmann2023,GuEtAl2024,LinEtAl2024}.
In particular, {qLDPC codes with linear confinement, where the reduced weight of any sufficiently small error is bounded by a constant multiple of its syndrome weight, admit a \emph{sustainable threshold} under local stochastic noise~\cite{Quintavalle2020}: below a physical error rate independent of the number of QEC cycles, the logical error rate is exponentially suppressed in the code distance following an ideal final syndrome measurement.}
{Moreover,} computationally efficient single-shot decoders have been constructed for several concrete qLDPC families, such as quantum expander codes~\cite{FawziGrospellierLeverrier2018,Grospellier2019ConstantTime}, quantum Tanner codes~\cite{LeverrierZemor2022Construction,LeverrierZemor2022Decoding,GuEtAl2024}, and asymptotically good quantum locally testable codes (qLTCs)~\cite{GayJeronimo2026,bafna2026goodquantumlocallytestable,chen2026cubicalsheafcomplexesconstant,HanLiu2026}.
Integrating them into fault-tolerant architectures can substantially reduce the overall time overhead of quantum computation~\cite{Yamasaki2024,NguyenPattison2024,HanLiu2026}.

{However, these guarantees have largely assumed stochastic Pauli noise, whereas realistic hardware is also subject to a wide variety of more general noise processes.}
For example, control imperfections such as pulse miscalibration and frequency detuning induce coherent gate deviations~\cite{FengEtAl2016,PollorenoYoung2022,BravyiEtAl2018}, while environmental coupling can induce energy relaxation, resulting in amplitude damping noise~\cite{Leung1997ApproximateQEC}.
{Unlike stochastic Pauli faults, such noise involves coherent superpositions of error configurations that can persist even after syndrome measurements and thus lies outside the stabilizer formalism~\cite{Gottesman1997}, rendering large-scale classical simulation~\cite{Gottesman1997,AaronsonGottesman2004} and rigorous threshold analysis notoriously difficult.}
{While coherent noise QEC has been extensively studied in the standard setting~\cite{DarmawanPoulin2017,BravyiEtAl2018,BealeEtAl2018,VennBeri2020,IversonPreskill2020,VennEtAl2023,MartonAsboth2023,BehrendsBeri2025a,BehrendsBeri2025b,YangEtAl2026,Han2026}, far less is known in the single-shot regime. Ref.~\cite{ChristandlFawziGoswami2026} has shown that quantum Tanner codes admit a single-shot decoder robust against general channel noise.
However, general structural conditions guaranteeing this robustness for broader code families remain unknown, and their methods do not apply to codes with sublinear distance such as quantum expander codes.}
{Recently, a new analytical approach was introduced to rigorously establish code-capacity thresholds for general qLDPC codes under coherent and general channel noise~\cite{Han2026}, with related techniques also applied to the mixed-state stability of two-dimensional non-Abelian topological order~\cite{KimMcGinley2026}.}

In this work, we establish threshold guarantees for single-shot QEC under {general circuit-level channel noise}.
{In our model, every elementary circuit location can be subject to arbitrary local CPTP noise, naturally capturing fault propagation, correlated data and readout errors, and coherent or non-Pauli processes.}
{We develop an analytical framework for establishing single-shot thresholds in this general setting. For $T$ consecutive single-shot QEC cycles followed by an ideal final recovery, we show that any qLDPC code family satisfying linear confinement up to scale $t$ (where both $t$ and the code distance $d$ grow as $\Omega(\log n)$ with the code length $n$) admits a {positive sustainable threshold} independent of $T$, below which the logical error rate in diamond norm is bounded by $nTe^{-\Omega(\min(t,d))}$, under the closeness-weight shadow decoder~\cite{Quintavalle2020}.}
{Furthermore, applying this framework, we demonstrate prominent examples of classically efficient single-shot decoders robust against general channel noise.}
Specifically, we show that quantum expander codes, quantum Tanner codes, and asymptotically good qLTCs {all achieve positive sustainable thresholds below which their final logical error rates are bounded by $nTe^{-\Omega(d)}$, with $O(n)$ sequential and $O(1)$ parallel classical decoding time per cycle.}

\section{{Setting} and main results}
\label{sec:model}

Consider an \(n\)-qubit stabilizer code of distance \(d\), with {a (possibly redundant) set of stabilizer checks} \(S_1,\ldots,S_m\) generating its stabilizer group \(\mathcal S\). 
{We consider qLDPC codes, where each check acts on at most $w$ qubits, each qubit participates in at most $v$ checks, and the number of checks satisfies $m \le m_0 n$, with $w, v, m_0$ constants independent of $n$.}

Given a Pauli operator \(E\), let \(|E|\) denote its weight and define its syndrome \(\sigma(E)\in\mathbb F_2^m\) by $ES_a=(-1)^{\sigma(E)_a}S_aE$.

{Conventional analyses of single-shot QEC~\cite{Bombin2015,BrownEtAl2016,FawziGrospellierLeverrier2018,Quintavalle2020,BreuckmannLonde2022,HiggottBreuckmann2023} assume phenomenological noise models that treat syndrome extraction as ideal up to independent readout flips, neglecting fault propagation and coherent errors. To capture general realistic hardware imperfections, we analyze single-shot QEC directly at the circuit level under general channel noise.}
In each correction cycle, each check is measured once using a fresh ancilla coupled only to the data qubits in its support{, via a circuit composed of} single-qubit preparations and measurements and one- and two-qubit Clifford gates.
{Bounded} check weights and qubit degrees allow these measurements to be scheduled {in} $O(1)$ depth {with} $O(n)$ circuit locations.
{A deterministic classical decoder then processes the measured syndrome $y\in\F_2^m$ to output} a Pauli correction $C(y)$, which is applied in parallel as single-qubit physical operations. {As is standard, classical decoding is treated as noiseless and instantaneous, using only the current syndrome record.}

We model noise at every elementary location, including preparations, gates, measurements, {idle steps} on data and ancilla qubits, and physical Pauli corrections. {At location $\lambda$ in cycle $j$, the noisy map $\widetilde{\mathcal G}_{j,\lambda}$ acts on the same input and output systems (including the classical outcome register for measurements) as the ideal map $\mathcal G_{j,\lambda}$. We characterize the physical noise strength by a parameter $p$:}
\begin{equation}
\frac12\norm{\widetilde{\mathcal G}_{j,\lambda}
-\mathcal G_{j,\lambda}}_\diamond\le p,
\label{eq:noise-model}
\end{equation}
{where $\frac12\norm{\cdot}_\diamond$ is the standard diamond distance between channels.}
{Within each parallel layer, noisy operations on disjoint supports act as a tensor product.}

{This model encompasses both stochastic and coherent errors on data and readout. Noisy gates, idles, and corrections can induce stochastic Pauli errors or coherent rotations on the data, while noisy ancilla operations and measurements corrupt the extracted syndrome.} Beyond random flips of syndrome bits, coherent readout errors can mix ideal syndrome sectors at the amplitude level and modify the conditional data state {while keeping the measurement record classical}~\cite{beale2023randomizedcompilingsubsystemmeasurements}. {Moreover, noisy data--ancilla interactions can couple data to the extracted syndrome, thereby capturing correlations between data and readout errors.}

{The logical performance over QEC cycles is naturally quantified by the distance between the induced logical channel and the identity.}
{Specifically, over $T$ cycles, the effective logical channel is}
\begin{equation}
 \cL_T=\mathcal D_{\mathrm{fin}}\circ\cA_T\circ\cdots\circ\cA_1\circ\mathrm{Enc},
 \label{eq:logical-channel}
\end{equation}
{where $\mathrm{Enc}(X)=V_{\mathrm{enc}}XV_{\mathrm{enc}}^\dagger$ is the ideal encoding channel on the logical system $L$ (with encoding isometry $V_{\mathrm{enc}}$), $\cA_j$ is the noisy single-shot QEC channel of cycle $j$ including syndrome extraction and physical correction, and $\mathcal D_{\mathrm{fin}}$ is the ideal terminal decoding channel performing noiseless syndrome extraction and minimum-weight Pauli recovery. The logical error rate is then given by $\frac12\norm{\cL_T-\id_L}_{\diamond}$.}

Our first result is that linear confinement {suffices for a single-shot threshold under general circuit-level channel noise.}
{For a Pauli error $E$, we define its reduced weight as}
\begin{equation}
 |E|_{\sigma}=\min_{\sigma(F)=\sigma(E)}|F|,
\end{equation}
{where the minimization runs over all Pauli operators $F$ with the same syndrome as $E$.}

{A code family satisfies \emph{linear confinement} up to scale $t$~\cite{Quintavalle2020} if there exists a constant $\kappa>0$ such that}
\begin{equation}
 |E|_{\sigma}\le t
 \quad\Longrightarrow\quad
 |E|_{\sigma}\le\kappa|\sigma(E)|.
 \label{eq:linear-confinement}
\end{equation}

{Intuitively, confinement ensures that small reduced-weight errors produce proportionally large syndromes, a property shared by important qLDPC families beyond qLTCs such as quantum expander codes~\cite{Quintavalle2020}.}

{In each single-shot QEC cycle, decoding is performed using} the \textit{closeness-weight shadow decoder}~\cite{Quintavalle2020}.

Closeness weight measures the maximum number of affected qubits or checks within {any} connected region of a prescribed size in the corresponding adjacency graph. Given the measured syndrome $y$, the decoder first finds a closest candidate syndrome $s$ {generated by} a Pauli error of bounded closeness weight, and then outputs a Pauli correction $C(y)$ of minimum closeness weight with syndrome $s$. {Formal} definitions are given in Sec. \ref{sec:framework}.

\begin{theorem}
\label{thm:confinement}
Consider a qLDPC code family with distance $d$ and linear confinement up to scale $t$, {where $t,d=\Omega(\log n)$, under the circuit-level general channel noise model of Eq.~\eqref{eq:noise-model}.}
Assuming the closeness-weight shadow decoder, there {exists a positive single-shot threshold $p_*$ independent of $n$ and $T$ such that for all $T\ge 1$ and $0\le p\le p_*$,}
\begin{equation}
 \frac12\norm{\cL_T-\id_L}_\diamond
 \le\min\left\{1,CTn \left(\frac{p}{p_*}\right)^{c\min(t,d)}\right\},
 \label{eq:confinement-bound}
\end{equation}
where $C$ and $c$ are positive constants independent of $n$ and $T$.
\end{theorem}

{The suppression scale} $\min(t,d)$ reflects the distinct roles of confinement and code distance. 
{Linear confinement bounds residual errors up to reduced weight $t$, while the distance $d$ ensures that zero-syndrome errors below weight $d$ act trivially on the code space. Because handling small connected error components requires both properties,} the exponential suppression is governed by the smaller of these two scales.
{For $\min(t,d)=\omega(\log n)$, the bound in Eq.~\eqref{eq:confinement-bound} vanishes as $n\to\infty$ for any $p<p_*$, establishing a threshold of at least $p_*$. Even in the boundary regime $\min(t,d)=\Theta(\log n)$, absorbing the linear prefactor $n$ into a constant rescaling of $p_*$ still ensures vanishing logical error and thus a positive threshold.}

The threshold established above is \emph{sustainable} in the sense of Ref.~\cite{Quintavalle2020}. {Denoting by $p_{\mathrm{th}}(T)$} the threshold for $T$ error correction cycles followed by an ideal final recovery, the sustainable threshold is defined as $\lim_{T\to\infty}{p_{\mathrm{th}}(T)}$. {Since Eq.~\eqref{eq:confinement-bound} depends on $T$ only through a linear prefactor while $p_*$ (and the resulting threshold) is independent of $T$, it immediately guarantees a positive sustainable threshold.} Moreover, {for any $p$ below threshold,} the same bound guarantees that logical information can be stored with logical error at most $\epsilon$ for
\begin{equation}
    {T_{\mathrm{mem}}}\geq\frac{\epsilon}{n}e^{\Omega(\min(t,d))}
\end{equation}
correction cycles, giving a lifetime that grows exponentially with $\min(t,d)$.

{Theorem~\ref{thm:confinement} provides a general structural guarantee for any linearly confined qLDPC code via a universal decoder. For practical single-shot fault tolerance, however, fast classical decoding is important to keep pace with constant-depth syndrome extraction. We further prove that sustainable thresholds persist under efficient single-shot decoders on the following prominent code families: quantum expander codes with parallel small-set flip decoding~\cite{FawziGrospellierLeverrier2018}, quantum Tanner codes with parallel mismatch decoding~\cite{GuEtAl2024}, and asymptotically good qLTCs with local decoding~\cite{GayJeronimo2026,bafna2026goodquantumlocallytestable,chen2026cubicalsheafcomplexesconstant,HanLiu2026}.}

\begin{theorem}
\label{thm:three}
{Consider quantum expander codes, quantum Tanner codes, and asymptotically good qLTCs under the circuit-level general channel noise model of Eq.~\eqref{eq:noise-model}, decoded in each cycle by their respective classically efficient single-shot decoders.} Let $\cL^{E}_T$, $\cL^{T}_T$, and $\cL^{Q}_T$ denote the resulting logical channels in Eq.~\eqref{eq:logical-channel}.
All three families admit single-shot thresholds $p_*^E, p_*^T, p_*^Q>0$ {independent of $n$ and $T$ such that for all $T\ge 1$ and any $p$ below the respective threshold,}
\begin{align}
 \frac12\norm{\cL^{E}_T-\id_L}_{\diamond}
  &\le \min\left\{1,C_E Tn \left(\frac{p}{p_*^E}\right)^{c_E\sqrt n}\right\},
  \label{eq:expander-main}\\
 \frac12\norm{\cL^{T}_T-\id_L}_{\diamond}
  &\le \min\left\{1,C_T Tn \left(\frac{p}{p_*^T}\right)^{c_T n}\right\},
  \label{eq:tanner-main}\\
 \frac12\norm{\cL^{Q}_T-\id_L}_{\diamond}
  &\le \min\left\{1,C_Q Tn \left(\frac{p}{p_*^Q}\right)^{c_Q n}\right\},
  \label{eq:qltc-main}
\end{align}
where {$C_E, C_T, C_Q$ and $c_E, c_T, c_Q$} are positive constants independent of $n$ and $T$.
{All decoders run in $O(n)$ sequential time and $O(1)$ parallel time using $O(n)$ words of memory per cycle.}
\end{theorem}

{This result establishes explicit, efficiently decodable families of single-shot QEC codes under general circuit-level noise.} In all these cases, the exponential suppression scales with their corresponding code distance.

\section{{Analytical framework and proof overview}}
\label{sec:framework}

{To prove the above results, we develop an analytical framework that  simultaneously controls residual errors and the logical action across consecutive single-shot QEC cycles.} In the presence of readout and circuit noise, a single-shot QEC cycle does not return the data to the code space. Instead, each cycle leaves a residual error that becomes the input to the next cycle, and under general channel noise this residual state can involve coherent superpositions across different syndrome sectors. Because single-shot decoding controls errors only when the input residual error is already locally sparse, establishing a threshold over $T$ cycles requires showing that the state remains in the locally sparse regime from cycle to cycle while preserving the encoded logical information. {Our analysis proceeds in three main steps} (see Appendices~\ref{app:general-noise-proofs}--\ref{app:criterion-proof} for full details):
\begin{enumerate}
\item We decompose the data space into logical and syndrome subsystems and restrict attention to the subspace spanned by syndrome sectors whose minimum-weight errors have small closeness weight {at a chosen scale $\ell$}. For inputs in this subspace, each QEC cycle can fail either by driving the state out of the subspace (with escape error $r_j$) or by inducing a logical error within the subspace (with logical error $\delta_j$). We show that these single-cycle errors accumulate at most linearly over $T$ cycles.
\item Using the channel expansion and resummation {technique}~\cite{Han2026,KimMcGinley2026}, we show that if the decoder contracts the closeness weight of residual errors and {the decoder correction (together with the residual errors) occupies only a small fraction of} any large connected component, then escaping the subspace requires $\Omega(\ell)$ circuit faults in a region of scale $\ell$, while inducing a logical error within the subspace requires {$\Omega(|K|)$ circuit faults in any connected component $K$ of size $|K|\ge d$.}
\item We prove Theorems~\ref{thm:confinement} and \ref{thm:three} by verifying these two decoder conditions: for Theorem~\ref{thm:confinement} using linear confinement and the closeness bound of the shadow decoder, and for Theorem~\ref{thm:three} using the contraction and bounded propagation of the constant-depth parallel decoders.
\end{enumerate}

To formalize the first step, we quantify the local sparsity of residual errors using closeness weight~\cite{Quintavalle2020}. Let $G_D$ be the data graph connecting data qubits that share a check, and let $G_S$ be the check graph connecting checks that share a data qubit. For a vertex subset $S$ of a graph $G'$ and a positive integer $\ell$, the closeness weight at scale $\ell$ is
\begin{equation}
 \|S\|_\ell^{G'}=
 \max_{\substack{K\subseteq V(G'),\,1\le|K|\le\ell\\
                  G'[K]\ \text{connected}}}|S\cap K|.
 \label{eq:sketch-closeness-weight}
\end{equation}
A small closeness weight $\|E\|_\ell^{G_D}:=\|\supp E\|_\ell^{G_D}\le a\ell$ means that $E$ affects at most $a\ell$ qubits in any connected region of size at most $\ell$, even when its total weight across the code is {$\Theta(n)$}.

For each valid syndrome $s\in\im\sigma$, choose a minimum-weight Pauli operator $M(s)$ with syndrome $s$. The operators $M(s)$ define a unitary decomposition $U:\cH_D\to\cH_L\otimes\cH_S$ mapping $M(s)V_{\mathrm{enc}}|\psi\rangle$ to $|\psi\rangle\otimes|s\rangle$, under which the ideal terminal decoder is the partial trace $\mathcal D_{\mathrm{fin}}(\rho)=\Tr_S(U\rho U^\dagger)$. For a small constant $a>0$, let $\cH_{\mathcal G}=\Span\{|s\rangle:\|M(s)\|_\ell^{G_D}\le a\ell\}\subseteq\cH_S$ be the subspace of syndromes with locally sparse representatives. For inputs in $\cH_L\otimes\cH_{\mathcal G}$, let $r_j$ denote the diamond-norm error of truncating the output of cycle $j$ back to $\cH_L\otimes\cH_{\mathcal G}$, and let $\mathcal A_{j,\mathrm{res}}$ be the cycle channel compressed to $\cH_L\otimes\cH_{\mathcal G}$ on both input and output. We decompose the compressed channel as
\begin{equation}
 \mathcal A_{j,\mathrm{res}}
 =\id_L\otimes{\mathcal{S}_j}+\mathcal B_j,
 \qquad
 \|\mathcal B_j\|_\diamond\le\delta_j.
\end{equation}
Here $\id_L\otimes{\mathcal{S}_j}$ acts only on $\cH_{\mathcal G}$ and preserves the logical state, while $\mathcal B_j$ captures the logical error within $\cH_L\otimes\cH_{\mathcal G}$. Since $\mathcal{S}_j$ is constructed by truncating a channel expansion, it need not be completely positive or trace preserving, so composing $\id_L\otimes{\mathcal{S}_j}$ directly across $T$ cycles could amplify errors. In Lemma~\ref{lem:composition} (Appendix~\ref{app:general-noise-proofs}), we show that {$\mathcal{S}_j$} can be replaced within {diamond norm} $\delta_j+r_j$ by a CPTP channel $\widetilde{\mathcal{S}}_j$ on $\cH_{\mathcal G}$. Replacing each cycle on $\cH_L\otimes\cH_{\mathcal G}$ by $\id_L\otimes\widetilde{\mathcal{S}}_j$ step by step and applying the triangle inequality then yields
\begin{equation}
 \frac12\|\cL_T-\id_L\|_\diamond
 \le\min\left\{1,\sum_{j=1}^T
                  (\delta_j+r_j)\right\}.
 \label{eq:main-round-comparison}
\end{equation}

In the second step, we bound the escape error $r_j$ and the logical error $\delta_j$ using the channel expansion and resummation of Refs.~\cite{Han2026,KimMcGinley2026}. Let $\Lambda$ be the set of circuit locations in a QEC cycle. At each location $\lambda\in\Lambda$, we write the noisy channel as $\widetilde{\mathcal G}_\lambda=\mathcal G_\lambda+\Delta_\lambda$, where $\mathcal G_\lambda$ is the ideal map and $\Delta_\lambda$ is the fault map satisfying $\|\Delta_\lambda\|_\diamond\le2p$. Expanding the cycle channel over all fault subsets $F\subseteq\Lambda$ gives
\[
 \mathcal A_j=\sum_{F\subseteq\Lambda}\mathcal W_F,
\]
where $\mathcal W_F$ applies $\Delta_\lambda$ at locations $\lambda\in F$ and $\mathcal G_\lambda$ elsewhere. Bounding the terms $\mathcal W_F$ individually would introduce a factor $(1+2p)^{|\Lambda|}$ that grows exponentially with the circuit size $|\Lambda|=O(n)$. Instead, for any disjoint sets $A,Z\subseteq\Lambda$, we sum over all fault sets $F$ that contain $A$ and avoid $Z$:
\begin{equation}
 \mathcal W(A,Z)
 =\sum_{A\subseteq F\subseteq\Lambda\setminus Z}\mathcal W_F,
 \qquad
 \|\mathcal W(A,Z)\|_\diamond\le(2p)^{|A|}.
 \label{eq:resummation}
\end{equation}
At each unrestricted location $\lambda\notin A\cup Z$, summing over whether $\lambda\in F$ recombines $\mathcal G_\lambda+\Delta_\lambda$ into the actual CPTP map $\widetilde{\mathcal G}_\lambda$ of diamond norm $1$ before the norm is taken, {while locations in $Z$ carry ideal CPTP maps $\mathcal G_\lambda$ of diamond norm $1$,} leaving only a factor of $2p$ for each fault location in $A$ (Lemma~\ref{lem:resummation}).

Because the syndrome extraction circuit has constant depth, a fault at location $\lambda\in F$ propagates to a connected set $Q_\lambda$ of $O(1)$ data qubits and classical record bits. To bound the escape error $r_j$, we use the decoder's contraction of closeness weight (Condition~1 of Proposition~\ref{prop:sparse-criterion}): when the syndrome error has small closeness weight, the ideal correction $C(y)$ reduces the closeness weight of the residual error sufficiently below the subspace bound $a\ell$ that small additional errors from syndrome extraction and physical correction still leave the output inside $\cH_L\otimes\cH_{\mathcal G}$. Consequently, an input state in $\cH_L\otimes\cH_{\mathcal G}$ can escape from $\cH_L\otimes\cH_{\mathcal G}$ only if $\Omega(\ell)$ fault locations in $F$ occur near a connected region of scale $\ell$. For each such region, letting $A$ be the fault locations whose propagated supports intersect the region and $Z$ the remaining locations touching the region or its boundary, resumming all exterior locations via Eq.~\eqref{eq:resummation} and summing over connected regions yields, for sufficiently small $p$ (Lemma~\ref{lem:escape}),
\begin{equation}
 r_j\le \sqrt n\,e^{-\Omega(\ell)},
\end{equation}
where the factor $\sqrt n$ arises {from taking the square root when} converting {an $O(n)e^{-\Omega(\ell)}$} population leakage bound into a diamond-norm bound that also controls coherent cross terms between $\cH_L\otimes\cH_{\mathcal G}$ and its complement {(with the exponent growing as $\Omega(\ell\log(p_*/p))$ as $p\to0$)}.

To bound the logical error $\delta_j$ within $\cH_L\otimes\cH_{\mathcal G}$, note that {for each fault set $F$, syndrome sector transition, and measurement record $y$}, the action on the code space is carried by zero-syndrome Pauli operators supported in {the data vertices of} the union $\mathcal R_F$ of the propagated fault supports $Q_F$, the input and output residual error supports, and the correction support $\supp C(y)$. Since no check connects distinct connected components of $\mathcal R_F$, the restriction of these operators to any component of size less than $d$ has zero syndrome and weight below $d$. Therefore, it is a stabilizer and acts trivially on $\cH_L$. Thus terms whose components all have size below $d$ contribute only to $\id_L\otimes{\mathcal{S}_j}$, and only terms containing at least one component of size at least $d$ contribute to $\mathcal B_j$. Suppose that every such large component $K$ (with $|K|\ge d$) {involves at least $\alpha_*|K|$} fault locations in $F$ in the current cycle (Condition~2 of Proposition~\ref{prop:sparse-criterion}). Grouping the expansion of $\mathcal A_{j,\mathrm{res}}$ by the support set $S=\mathcal R_F$ with $\nu_d(S)$ components of size at least $d$, we introduce the interpolation polynomial~\cite{Han2026}
\begin{equation}
 \mathcal T(\tau)
 =\sum_S\tau^{\nu_d(S)}\widetilde{\mathcal W}_S,
 \qquad 0\le\tau\le1,
\end{equation}
for which $\mathcal T(1)=\mathcal A_{j,\mathrm{res}}$ and $\mathcal T(0)=\id_L\otimes{\mathcal{S}_j}$, so that
\begin{equation}
 \mathcal B_j=\mathcal T(1)-\mathcal T(0)=\int_0^1\mathcal T'(\tau)\,d\tau.
\end{equation}
Differentiating $\mathcal T(\tau)$ {and expanding $\tau=1+(\tau-1)$ on the remaining large components isolates compatible families of large components} while resumming the exterior fault locations via Eq.~\eqref{eq:resummation}, suppressing {each} large component $K$ by $(2p)^{\alpha_*|K|}$ {(up to a constant factor per vertex)}. Summing over connected sets of size $|K|\ge d$ and integrating over $\tau$ gives, for sufficiently small $p$ (Lemma~\ref{lem:components}),
\begin{equation}
 \delta_j\le n e^{-\Omega(d)}.
\end{equation}
Thus escape from the sparse residual subspace is suppressed on the closeness scale $\ell$, whereas logical errors within the subspace are suppressed on the scale of the code distance $d$ (Condition~1).

In the final step, we verify the two decoder conditions of Proposition~\ref{prop:sparse-criterion} for the decoders in Theorems~\ref{thm:confinement} and \ref{thm:three}. For a general qLDPC code with linear confinement up to scale $t$, we set $\ell=\min\{\lfloor t\rfloor,d-1\}$ and use the closeness-weight shadow decoder~\cite{Quintavalle2020}, which, given a measurement record $y\in\F_2^m$, outputs a Pauli correction $C(y)$ via
\begin{equation}
 \begin{aligned}
 \mathcal H&=\{\sigma(E):\|E\|_\ell^{G_D}\le\ell/32\},\\
 \widehat u(y)&\in\operatorname*{argmin}_{u:\,y+u\in\mathcal H}
                     \|u\|_{v\ell}^{G_S},\\
 C(y)&\in\operatorname*{argmin}_{E:\,\sigma(E)=y+\widehat u(y)}
                     \|E\|_\ell^{G_D}.
 \end{aligned}
 \label{eq:sketch-shadow-decoder}
\end{equation}
Because linear confinement applies to every connected error component of size below $\ell\le t$, it ensures that $C(y)$ contracts the closeness weight of the residual error when the syndrome error has small closeness weight (Proposition~\ref{prop:sparse-criterion}), yielding $r_j\le\sqrt n\,e^{-\Omega(\min(t,d))}$. Moreover, by Eq.~\eqref{eq:sketch-shadow-decoder}, the correction $C(y)$ satisfies $\|C(y)\|_\ell^{G_D}\le\ell/32$ for every record $y$. Consequently, $C(y)$ together with the input and output residual errors can cover only a small fraction of any connected component $K$ of size $|K|\ge d$, forcing the remaining vertices of $K$ to come from $\Omega(|K|)$ fault locations in the current cycle (Condition~2). This gives $\delta_j\le n e^{-\Omega(d)}$, and Eq.~\eqref{eq:main-round-comparison} establishes Theorem~\ref{thm:confinement} (Appendix~\ref{app:confinement}).

For quantum expander, quantum Tanner, and {asymptotically good qLTCs}, their respective parallel decoders satisfy a deterministic contraction bound on the reduced weight modulo stabilizers $\red{\cdot}$ in each CSS sector: for a data error $e$, syndrome error $u$, and check matrix $H$,
\begin{equation}
 \red{e+D(He+u)}\le\theta\red e+\gamma|u|,
 \qquad 0\le\theta<1,
 \label{eq:sketch-decoder-contraction}
\end{equation}
within the decoder's correction range ($\Theta(\sqrt n)$
for quantum expander codes and $\Theta(n)$ for quantum Tanner codes
and good qLTCs), where a constant number of parallel update layers makes $\theta$ sufficiently small. For quantum expander codes ($d=\Theta(\sqrt n)$), localizing Eq.~\eqref{eq:sketch-decoder-contraction} to connected regions of scale $\ell=\Theta(\sqrt n)$ establishes Condition~1 in closeness weight; for quantum Tanner {codes} and {good qLTCs} ($d=\Theta(n)$), we take $\ell=n$, where closeness weight equals ordinary Hamming weight and Eq.~\eqref{eq:sketch-decoder-contraction} gives Condition~1 directly. Furthermore, because all three decoders run for a constant number of local update layers, $\supp C(y)$ {lies within} $O(1)$ graph distance {of} the input residual error and the fault support $Q_F$. Together with the small closeness weight of the input and output residuals, this locality automatically ensures that {every component $K$ of size at least $d$ contains $\Omega(|K|)$ fault locations} (Condition~2; Theorem~\ref{thm:local-transfer} in Appendix~\ref{app:local-proof}). Combining the resulting bounds on $r_j$ and $\delta_j$ via Eq.~\eqref{eq:main-round-comparison} proves Theorem~\ref{thm:three} (Appendices~\ref{app:expander}--\ref{app:qltc}).

\section{Discussion}
\label{sec:discussion}

In this work, we {lift} single-shot QEC to general circuit-level channel noise {including coherent and non-Pauli faults}, establishing sustainable thresholds both for general qLDPC codes with linear confinement and, under classically efficient decoders, for quantum expander codes, quantum Tanner codes, and {asymptotically good qLTCs}. {Conceptually, our framework decouples the general quantum-channel analysis from specific code and decoder designs: any qLDPC code family and classical decoder satisfying two deterministic Pauli-level properties---local residual contraction and proportional fault density on large error clusters---automatically inherit a circuit-level sustainable threshold, without requiring noise twirling or quantum-aware decoding.} {These results place single-shot fault-tolerant architectures on a rigorous footing for realistic implementations of quantum computation.}

{Looking ahead, a natural next step is to extend these general-noise guarantees from quantum memory to full fault-tolerant computation, incorporating logical operations as well as practical implementation considerations such as classical decoding latency. In addition, our noise model assumes that local error channels act independently across circuit locations and correction cycles. In realistic devices, however, coupling to a common bath or slow control drift can generate non-Markovian noise with correlations across both space and time~\cite{TerhalBurkard2005}. Because a persistent environment couples the system across cycles and prevents the multi-cycle evolution from factoring into independent channels, establishing sustainable single-shot thresholds in non-Markovian settings remains an important future direction.}

\section*{Acknowledgments}
 Z.H., Y.Z., and Z.-W.L.\ are supported in part by NSFC under Grant No.~12475023, Dushi Program, and a startup funding from YMSC.
\\
\section*{AI disclosure}
The authors conceived the problem and proof strategy, and used generative AI tools to assist with routine calculations. The authors independently verified all derivations and take full responsibility for the results and presentation.

\bibliography{ref}

\onecolumngrid
\appendix
\phantomsection
\addcontentsline{toc}{part}{Appendices}
\section{General threshold framework}
\label{app:general-noise-proofs}

\subsection{Notations}
Throughout the appendices, consider an $n$-qubit stabilizer code encoding $k$ logical qubits, with code distance $d$. Its stabilizer group $\mathcal S$ is generated by a possibly redundant list of commuting Hermitian Pauli checks $S_1,\ldots,S_m$, and the code space is their common $+1$ eigenspace. Each check acts on at most $w$ data qubits, each data qubit belongs to at most $v$ checks, and $m\le m_0n$. The positive integer bounds $w,v$ and the constant $m_0>0$ are independent of $n$. The distance $d$ is the minimum weight of a Pauli that commutes with every check but is not a stabilizer up to phase.

Let \(\mathcal P_n=\{I,X,Y,Z\}^{\otimes n}\) be the set of \(n\)-qubit Pauli operators. For a Pauli operator \(E\in\mathcal P_n\), its support \(\operatorname{supp} E\subseteq\{1,\ldots,n\}\) is the set of qubits on which \(E\) acts nontrivially, \(|E|=|\operatorname{supp} E|\) is its weight, and \(E|_K\) denotes its restriction to a subset \(K\subseteq\{1,\ldots,n\}\). The syndrome \(\sigma(E)\in\mathbb F_2^m\) is the binary vector defined by \(ES_a=(-1)^{\sigma(E)_a}S_aE\) for \(a=1,\ldots,m\), where for any binary vector we likewise write \(\operatorname{supp}(\cdot)\) for the set of nonzero coordinates and \(|\cdot|\) for the Hamming weight. The reduced weight of \(E\) is defined as
\begin{equation}
|E|_\sigma=\min_{\substack{F\in\mathcal P_n\\\sigma(F)=\sigma(E)}}|F|.    
\end{equation}

The data and logical Hilbert spaces are \(\cH_D=(\mathbb C^2)^{\otimes n}\) and \(\cH_L=(\mathbb C^2)^{\otimes k}\). Let \(V_{\mathrm{enc}}:\cH_L\to\cH_D\) be the encoding isometry onto the code space, with encoding channel \(\mathrm{Enc}(\rho_L)=V_{\mathrm{enc}}\rho_LV_{\mathrm{enc}}^\dagger\). The subsystem labels \(D,L,S,{Y}\) denote the data, logical, syndrome, and classical record systems, respectively. For an operator \(X\), \(\|X\|\) denotes its operator norm and \(\|X\|_1=\Tr\sqrt{X^\dagger X}\) its trace norm; for a linear map \(\Phi\) on operators, \(\|\Phi\|_\diamond=\sup_{\|X\|_1\le 1}\|(\Phi\otimes\id_R)(X)\|_1\) denotes its diamond norm, where \(R\) ranges over arbitrary reference systems.

In QEC cycle \(j=1,2,\ldots\), let \(\mathcal G_{j,\lambda}\) denote the ideal CPTP map at circuit location \(\lambda\), and let \(\widetilde{\mathcal G}_{j,\lambda}\) denote its noisy CPTP implementation on the same input and output systems (including the classical outcome register for measurements), satisfying
\begin{equation}
\frac12\bigl\|\widetilde{\mathcal G}_{j,\lambda}-\mathcal G_{j,\lambda}\bigr\|_\diamond\le p.
\label{eq:appendix-local-noise}
\end{equation}
Operations on disjoint supports within each parallel layer form a tensor product. Based on the measurement record \(y\in\F_2^m\) of the current cycle, a noiseless deterministic decoder outputs a Pauli correction \(C(y)\in\mathcal P_n\), whose single-qubit physical implementations (including idle locations where \(C(y)\) acts as the identity) also satisfy Eq.~\eqref{eq:appendix-local-noise}. Tracing out the classical record at the end of cycle \(j\) yields the single-cycle CPTP channel \(\mathcal A_j\) on the data.

\subsection{Extraction circuit and syndrome coordinates}
\label{app:rounds}

In our circuit-level model, each check measurement is implemented by a sequence of noisy preparations, gates, measurements, and idle steps. To keep fault propagation local and bound the number of idle locations per qubit, we schedule all check measurements in a QEC cycle within constant depth.

Two checks can be measured simultaneously whenever their data supports are disjoint. To schedule the measurements, we define the check graph \(G_S\) with vertex set \(\{1,\ldots,m\}\), where distinct checks \(a,b\) are adjacent whenever \(\supp S_a\cap\supp S_b\ne\varnothing\). Writing \(\Delta(G')\) for the maximum degree of a graph \(G'\), the qLDPC bounds imply \(\Delta(G_S)\le w(v-1)\), so coloring the vertices of \(G_S\) partitions the checks into at most \(\Delta(G_S)+1\le w(v-1)+1\) batches with disjoint data supports. For each check \(S_a\), we prepare a fresh \(\ket{+}\) ancilla in one layer, apply ancilla-controlled single-qubit Pauli gates on \(\supp S_a\) in at most \(w\) layers to implement \(\operatorname{controlled}(S_a)\), and measure the ancilla in the \(X\) basis in one layer. Executing checks of the same color in parallel, with idle operations on unused qubits, completes syndrome extraction in constant depth at most
\begin{equation}
h=[w(v-1)+1](w+2).
\label{eq:location-count}
\end{equation}
Since each layer acts on at most \(n+m\) data and ancilla qubits and \(m\le m_0n\), a complete QEC cycle has \(O(n)\) noisy circuit locations, including idles and the final layer of \(n\) single-qubit Pauli corrections, and uses \(O(n)\) ancilla qubits and classical record bits.

Because each check circuit couples only data qubits within a common support \(\supp S_a\) and writes its outcome to the classical bit \(y_a\), fault propagation and spatial clustering are governed by two additional bounded-degree graphs. The data graph \(G_D\) has vertex set \(\{1,\ldots,n\}\), with distinct data qubits adjacent whenever some measured check acts on both, so \(\Delta(G_D)\le v(w-1)\). Moreover, since a fault during extraction can corrupt both data qubits and classical measurement outcomes, we form the graph \(G\) by adjoining to \(G_D\) a record vertex \({Y_a}\) for each check \(S_a\) and connecting \({Y_a}\) to every data qubit in \(\supp S_a\). The graph \(G\) has bounded degree and \(O(n)\) vertices; we identify the support of any binary record in \(\F_2^m\) with the corresponding subset of record vertices \(\{{Y_a}\}\).

For a single check \(S_a\), preparing \(\ket{+}\), applying \(\operatorname{controlled}(S_a)\), and measuring the ancilla in the \(X\) basis with outcome \((-1)^{y_a}\) applies the projector
\begin{equation}
\langle(-1)^{y_a}_X|\operatorname{controlled}(S_a)|+\rangle
=\frac{I+(-1)^{y_a}S_a}{2}.
\end{equation}
Since the checks commute, the ideal extraction channel, including its classical output record, is
\begin{equation}
\rho\longmapsto(\Pi_y\rho\Pi_y)_y,\qquad
\Pi_y=\prod_a\frac{I+(-1)^{y_a}S_a}{2}.
\label{eq:ideal-instrument}
\end{equation}
When the check list is redundant, \(\Pi_y=0\) for inconsistent records \(y\); the nonzero projectors correspond to the valid syndromes \(s\in\im\sigma\) and satisfy $\sum_{s\in\im\sigma}\Pi_s=I$.

A QEC cycle acts on the residual state left by earlier cycles, which need not lie in the code space and can retain coherence across different syndrome subspaces. To track how each cycle acts on the encoded information across the entire data space \(\cH_D\), we decompose \(\cH_D\) into a logical subsystem and a syndrome subsystem. For each \(s\in\im\sigma\), let \(M(s)\in\mathcal P_n\) be a minimum-weight Pauli operator with syndrome \(\sigma(M(s))=s\), and let \(\cH_S\) be the syndrome space with orthonormal basis \(\{\ket{s}:s\in\im\sigma\}\). Since \(M(s)\) maps the code space isometrically onto \(\Pi_s\cH_D\), we define a unitary \(U:\cH_D\to\cH_L\otimes\cH_S\) by its action on every \(|\psi\rangle\in\cH_L\):
\begin{equation}
U M(s)V_{\mathrm{enc}}|\psi\rangle
=|\psi\rangle\otimes|s\rangle,
\label{eq:syndrome-coordinates}
\end{equation}
whose component in sector \(s\) is
\begin{equation}
(I_L\otimes\langle s|)U
=V_{\mathrm{enc}}^\dagger M(s)^\dagger\Pi_s.
\label{eq:syndrome-coordinates-mwd}
\end{equation}
Under this decomposition, tracing out the syndrome subsystem gives the terminal decoding channel:
\begin{equation}
\begin{aligned}
\mathcal D_{\mathrm{fin}}(\rho)
&=\Tr_S(U\rho U^\dagger)\\
&=\sum_{s\in\im\sigma}
V_{\mathrm{enc}}^\dagger M(s)^\dagger\Pi_s\rho\Pi_s M(s)V_{\mathrm{enc}}.
\end{aligned}
\label{eq:terminal}
\end{equation}
This channel performs a noiseless syndrome measurement, applies the minimum-weight Pauli correction \(M(s)^\dagger=M(s)\), and decodes back to \(\cH_L\). Consequently, any trace-preserving map on \(\cH_L\otimes\cH_S\) of the form \(\id_L\otimes\Phi_S\) leaves the logical state unchanged after terminal decoding \(\mathcal D_{\mathrm{fin}}\). For \(T\ge0\) QEC cycles, the overall logical channel is
\begin{equation}
\mathcal L_T=\mathcal D_{\mathrm{fin}}\circ\mathcal A_T\circ\cdots\circ\mathcal A_1\circ\mathrm{Enc},
\qquad \mathcal L_0=\mathcal D_{\mathrm{fin}}\circ\mathrm{Enc}=\id_L.
\label{eq:appendix-logical-channel}
\end{equation}

\subsection{Residual channels and composition}
Single-shot decoding controls errors only when the residual error entering a QEC cycle is sufficiently small. We capture this requirement by fixing a set of allowed residual syndromes \(\mathcal G\subseteq\im\sigma\) containing \(0\), which defines the residual syndrome subspace \(\cH_{\mathcal G}=\Span\{\ket{s}:s\in\mathcal G\}\subseteq\cH_S\) and the corresponding residual subspace \(\cH_L\otimes\cH_{\mathcal G}\) under the decomposition \(U\). For an input state in \(\cH_L\otimes\cH_{\mathcal G}\), a noisy QEC cycle can either take the state outside the residual subspace \(\cH_L\otimes\cH_{\mathcal G}\) or induce a logical error within \(\cH_L\otimes\cH_{\mathcal G}\).

To quantify these two effects, write \(\Ad_V(X)=VXV^\dagger\) for any linear operator \(V\), let \(i:\cH_{\mathcal G}\to\cH_S\) be the subspace inclusion, and set \(J=I_L\otimes i\) and \(P=JJ^\dagger\). In the decomposition \(U\), the cycle-\(j\) channel is \(\widehat{\mathcal A}_j=\Ad_U\circ\mathcal A_j\circ\Ad_{U^\dagger}\), and its compression to \(\cH_L\otimes\cH_{\mathcal G}\) is \(\mathcal A_{j,\mathrm{res}}:=\Ad_{J^\dagger}\circ\widehat{\mathcal A}_j\circ\Ad_J\). When no logical error occurs within the residual subspace, \(\mathcal A_{j,\mathrm{res}}\) has the form \(\id_L\otimes{\mathcal{S}_j}\), preserving the logical subsystem while updating the residual syndrome in \(\cH_{\mathcal G}\). In our later expansion, however, \({\mathcal{S}_j}\) is only a linear map and need not be CPTP; hence \(\norm{\id_L\otimes{\mathcal{S}_j}}_\diamond\) may exceed \(1\), and composing \(\id_L\otimes{\mathcal{S}_j}\) across multiple cycles could amplify the single-cycle errors. The following lemma avoids this by replacing \({\mathcal{S}_j}\) with a CPTP channel on \(\cH_{\mathcal G}\) of diamond norm \(1\), so that the single-cycle logical error \(\delta_j\) and escape error \(r_j\) add linearly over \(T\) cycles.

\begin{lemma}
\label{lem:composition}
Suppose that in each QEC cycle \(j\), the compression of \(\widehat{\mathcal A}_j\) to the residual subspace \(\cH_L\otimes\cH_{\mathcal G}\) satisfies
\begin{equation}
\mathcal A_{j,\mathrm{res}}:=\Ad_{J^\dagger}\circ\widehat{\mathcal A}_j\circ\Ad_J
=\id_L\otimes{\mathcal{S}_j}+\mathcal B_j,
\qquad \norm{\mathcal B_j}_\diamond\le\delta_j,
\label{eq:good-good-remainder}
\end{equation}
for a linear map \({\mathcal{S}_j}\) on operators on \(\cH_{\mathcal G}\) and a remainder map \(\mathcal B_j\) on operators on \(\cH_L\otimes\cH_{\mathcal G}\), and define the escape error
\begin{equation}
r_j:=\norm{(\id-\Ad_P)\circ\widehat{\mathcal A}_j\circ\Ad_J}_\diamond.
\label{eq:escape-diamond}
\end{equation}
Then for every integer \(T\ge0\), the \(T\)-cycle logical channel in Eq.~\eqref{eq:appendix-logical-channel} satisfies
\begin{equation}
\frac12\norm{\mathcal L_T-\id_L}_\diamond
\le\min\left\{1,\sum_{j=1}^T \bigl(\delta_j+r_j\bigr)\right\}{.}
\label{eq:composition-result}
\end{equation}
\end{lemma}

\begin{proof}
Since \(P=JJ^\dagger\), we have \(\Ad_J\circ\mathcal A_{j,\mathrm{res}}=\Ad_P\circ\widehat{\mathcal A}_j\circ\Ad_J\). Combining Eqs.~\eqref{eq:good-good-remainder} and \eqref{eq:escape-diamond} gives the decomposition on the full output space
\begin{equation}
\widehat{\mathcal A}_j\circ\Ad_J
=\Ad_J\circ(\id_L\otimes{\mathcal{S}_j})+\mathcal E_j,
\qquad
\norm{\mathcal E_j}_\diamond\le\varepsilon_j
:=\delta_j+r_j.
\label{eq:linear-residual-comparison}
\end{equation}

To replace \({\mathcal{S}_j}\) by a CPTP channel on \(\cH_{\mathcal G}\), define the CPTP map from \(\cH_S\) to \(\cH_{\mathcal G}\) by
\begin{equation}
\mathcal R_{\mathcal G}(\rho_S)=i^\dagger\rho_S i+
\Tr[(I-ii^\dagger)\rho_S]|0\rangle\langle0|,
\label{eq:residual-reset}
\end{equation}
which projects onto \(\cH_{\mathcal G}\) and resets the remaining population to \(|0\rangle\in\cH_{\mathcal G}\), so that \(\mathcal R_{\mathcal G}\circ\Ad_i=\id_{\mathcal G}\). Fixing a logical density operator \(\tau_L\), the map on \(\cH_{\mathcal G}\) defined by
\begin{equation}
\widetilde{\mathcal{S}}_j(\rho_{\mathcal G})=\bigl(\mathcal R_{\mathcal G}\circ\Tr_L
\circ\widehat{\mathcal A}_j\circ\Ad_J\bigr)
(\tau_L\otimes\rho_{\mathcal G})
\label{eq:residual-channel}
\end{equation}
is a composition of CPTP maps and is therefore CPTP. Since \(\bigl(\mathcal R_{\mathcal G}\circ\Tr_L\circ\Ad_J\circ(\id_L\otimes{\mathcal{S}_j})\bigr)(\tau_L\otimes\rho_{\mathcal G})={\mathcal{S}_j}(\rho_{\mathcal G})\), substituting Eq.~\eqref{eq:linear-residual-comparison} into Eq.~\eqref{eq:residual-channel} and using the contractivity of CPTP maps under the diamond norm gives \(\norm{\widetilde{\mathcal{S}}_j-{\mathcal{S}_j}}_\diamond\le\norm{\mathcal E_j}_\diamond\le\varepsilon_j\). Since \(\norm{\Ad_J\circ(\id_L\otimes(\widetilde{\mathcal{S}}_j-{\mathcal{S}_j}))}_\diamond=\norm{\widetilde{\mathcal{S}}_j-{\mathcal{S}_j}}_\diamond\), the triangle inequality yields
\begin{equation}
\frac12\norm{\widehat{\mathcal A}_j\circ\Ad_J
-\Ad_J\circ(\id_L\otimes\widetilde{\mathcal{S}}_j)}_\diamond
\le\varepsilon_j=\delta_j+r_j.
\label{eq:one-round-comparison}
\end{equation}

Setting \(\mathcal F_j=\id_L\otimes\widetilde{\mathcal{S}}_j\) and \(\mathcal E_0(\rho_L)=\rho_L\otimes|0\rangle\langle0|\), we expand the \(T\)-cycle difference for \(T\ge1\) as
\begin{equation}
\begin{split}
 &\widehat{\mathcal A}_T\circ\cdots\circ\widehat{\mathcal A}_1\circ\Ad_J\circ\mathcal E_0
   -\Ad_J\circ\mathcal F_T\circ\cdots\circ\mathcal F_1\circ\mathcal E_0\\
 &\quad=\sum_{j=1}^T
   \widehat{\mathcal A}_T\circ\cdots\circ\widehat{\mathcal A}_{j+1}
   \circ(\widehat{\mathcal A}_j\circ\Ad_J-\Ad_J\circ\mathcal F_j)
   \circ\mathcal F_{j-1}\circ\cdots\circ\mathcal F_1\circ\mathcal E_0.
\end{split}
 \label{eq:telescope}
\end{equation}
Because every \(\mathcal F_i\) and \(\widehat{\mathcal A}_i\) is CPTP, Eq.~\eqref{eq:one-round-comparison} bounds the half-diamond norm of the \(j\)th summand by \(\varepsilon_j=\delta_j+r_j\). Finally, since \(\mathcal L_T=\Tr_S\circ\widehat{\mathcal A}_T\circ\cdots\circ\widehat{\mathcal A}_1\circ\Ad_J\circ\mathcal E_0\) and \(\Tr_S\circ\Ad_J\circ\mathcal F_T\circ\cdots\circ\mathcal F_1\circ\mathcal E_0=\id_L\), contractivity under \(\Tr_S\) and the triangle inequality give Eq.~\eqref{eq:composition-result}, where the upper bound \(1\) holds for any two channels and the case \(T=0\) is immediate from \(\mathcal L_0=\id_L\).
\end{proof}

For the escape estimates below, choose a Stinespring representation of the actual QEC cycle restricted to residual inputs:
\begin{equation}
 \begin{aligned}
 V_j&:\cH_L\otimes\cH_{\mathcal G}
 \longrightarrow\cH_L\otimes\cH_S\otimes\cH_{E_j},\\
 \widehat{\mathcal A}_j\circ\Ad_J
 &=\Tr_{E_j}\circ\Ad_{V_j}.
 \end{aligned}
 \label{eq:cycle-stinespring}
\end{equation}
Here $V_j$ is an isometry and $\cH_{E_j}$ is its auxiliary dilation space.

\subsection{Residual spaces and the sparse criterion}
\label{sec:sparse}
\label{app:sparse-transition}

In the preceding subsection, the residual subspace $\cH_L\otimes\cH_{\mathcal G}$ was defined for a general set of allowed syndromes $\mathcal G\subseteq\im\sigma$. To specify $\mathcal G$ concretely, we require that the residual error contain only a small number of faults in any connected region of scale $\ell$, even when its total weight across the code is large. Following Ref.~\cite{Quintavalle2020}, we measure this local concentration on the graphs of Appendix~\ref{app:rounds} using closeness weight. For a finite graph $G'$, a vertex subset $S\subseteq V(G')$, and a positive integer $\ell$, define
\begin{equation}
 \|S\|_\ell^{G'}=
 \max_{\substack{K\subseteq V(G'),\,1\le |K|\le\ell\\G'[K]\ \text{connected}}}
       |S\cap K|,
 \label{eq:closeness-weight}
\end{equation}
where $G'[K]$ denotes the induced subgraph. For a Pauli operator $E\in\mathcal P_n$ and a binary vector $u\in\F_2^m$, we write $\|E\|_\ell^{G_D}:=\|\supp E\|_\ell^{G_D}$ and $\|u\|_\ell^{G_S}:=\|\supp u\|_\ell^{G_S}$. Closeness weight is monotone and subadditive under union, and for any connected set $K\subseteq V(G')$ it satisfies
\begin{equation}
 |S\cap K|\le
 \left(\frac{2|K|}{\ell}+1\right)\|S\|_\ell^{G'}.
 \label{eq:closeness-cover}
\end{equation}
To see this, choose a spanning tree of $G'[K]$ and traverse each of its $|K|-1$ edges once in each direction to obtain a closed walk {visiting $2|K|-1$ vertices (with multiplicity)} that covers $K$. Partitioning this walk into $r\le\lceil(2|K|-1)/\ell\rceil\le(2|K|/\ell)+1$ consecutive segments of {at most $\ell$ vertices} covers $K=\bigcup_{j=1}^r K_j$ by connected subsets $K_j$ of size at most $\ell$, so $|S\cap K|\le\sum_{j=1}^r|S\cap K_j|\le(2|K|/\ell+1)\|S\|_\ell^{G'}$.

Using the minimum-weight Pauli representatives $M(s)$ from Appendix~\ref{app:rounds}, we define for each scale $\ell\ge1$ and parameter $a\ge0$ the residual projector
\begin{equation}
 P_a=\sum_{\substack{s\in\im\sigma\\\|M(s)\|_\ell^{G_D}\le a\ell}}\Pi_s.
 \label{eq:sparse-projector}
\end{equation}
Its range is the physical residual subspace spanned by all syndrome subspaces whose minimum-weight representatives have closeness weight at most $a\ell$, including coherent superpositions across these subspaces. Setting $\mathcal G=\{s\in\im\sigma:\|M(s)\|_\ell^{G_D}\le a\ell\}$ specifies $\cH_{\mathcal G}$ and the operators $i$, $J$, and $P=UP_aU^\dagger$ in Lemma~\ref{lem:composition}.

The propagated Paulis need not be the minimum-weight representatives used in $P_a$. The following bound shows how passing to a minimum-weight representative in the full syndrome class changes closeness weight.
\begin{lemma}
\label{lem:sparsification}
Let $\ell$ be a positive integer, $E$ an $n$-qubit Pauli operator, and $F$ any minimum-weight Pauli operator with syndrome $\sigma(E)$. If $\|E\|_\ell^{G_D}\le a\ell$ with $0\le a<1/4$, then
\begin{equation}
 \|F\|_\ell^{G_D}\le\frac{3a}{1-4a}\ell.
 \label{eq:sparsification}
\end{equation}
\end{lemma}
\begin{proof}
Let $C$ be a connected component of $\supp E\cup\supp F$. Every measured check has clique support in $G_D$, so no check can meet two distinct components. Since $EF$ has zero syndrome, its restriction to $C$ also has zero syndrome. Hence $E|_C$ and $F|_C$ have the same syndrome. Replacing $F|_C$ by $E|_C$ preserves the full syndrome, and minimum weight of $F$ gives the componentwise bound
\begin{equation}
 |\supp F\cap C|\le |\supp E\cap C|.
 \label{eq:component-minimality}
\end{equation}

For a connected patch $K$ with $1\le|K|\le\ell$, adjoin every component $C$ of $\supp E\cup\supp F$ that meets $K$, and call the resulting connected set $K_+$. Put $e=|\supp E\cap K_+|$. Summing Eq.~\eqref{eq:component-minimality} over the attached components gives
\begin{equation}
 |\supp F\cap K|\le |\supp F\cap K_+|\le e.
 \label{eq:sparsification-local-weight}
\end{equation}
Every vertex of $K_+\setminus K$ lies in an attached component and therefore in $\supp E\cup\supp F$. Together with Eq.~\eqref{eq:sparsification-local-weight}, this gives
\begin{equation}
 |K_+|\le |K|+|\supp E\cap K_+|+|\supp F\cap K_+|\le |K|+2e.
 \label{eq:sparsification-patch-size}
\end{equation}
Although $K_+$ may be larger than $\ell$, the cover bound~\eqref{eq:closeness-cover} applies to every connected set. Using $\|E\|_\ell^{G_D}\le a\ell$, Eq.~\eqref{eq:sparsification-patch-size}, and $|K|\le\ell$, we obtain
\begin{equation}
 e\le a(2|K_+|+\ell)\le a(3\ell+4e).
 \label{eq:sparsification-cover-bound}
\end{equation}
Since $a<1/4$, rearranging yields
\begin{equation}
 |\supp F\cap K|\le e\le\frac{3a}{1-4a}\ell.
 \label{eq:sparsification-patch-bound}
\end{equation}
Taking the maximum over these patches proves Eq.~\eqref{eq:sparsification}.
\end{proof}

For $0<b<1$, a Pauli of closeness at most $[b/(3+4b)]\ell$ has a minimum-weight syndrome representative of closeness at most $b\ell$, by Lemma~\ref{lem:sparsification}. Starting from radius $a\ell$ therefore leaves the margin $[b/(3+4b)-a]\ell$ for additional support.

To bound escape from $P_a$ and logical errors within it, we expand each QEC cycle in the differences between the actual and ideal local channels. In one QEC cycle, let $\Lambda_{\mathrm{ext}}$ and $\Lambda_{\mathrm{cor}}$ denote the sets of circuit locations for syndrome extraction and physical Pauli correction, respectively. Ordering all locations chronologically as $\Lambda=\Lambda_{\mathrm{ext}}\sqcup\Lambda_{\mathrm{cor}}=\{\lambda_1,\ldots,\lambda_{|\Lambda|}\}$, with $\lambda_1$ acting first, we write $\Delta_\lambda:=\widetilde{\mathcal G}_\lambda-\mathcal G_\lambda$ for each $\lambda\in\Lambda$, suppressing the cycle index $j$. For each fault set $F\subseteq\Lambda$, set $\mathcal G_\lambda^F=\Delta_\lambda$ if $\lambda\in F$ and $\mathcal G_\lambda^F=\mathcal G_\lambda$ if $\lambda\notin F$, and define
\begin{equation}
 \mathcal W_F^{{Y}}:=
 \mathcal G_{\lambda_{|\Lambda|}}^F\circ\cdots\circ
 \mathcal G_{\lambda_1}^F,
 \qquad
 \mathcal W_F:=\Tr_{{Y}}\circ\mathcal W_F^{{Y}}.
 \label{eq:physical-channel-terms}
\end{equation}
Multilinearity of composition gives the exact channel expansions
\begin{equation}
 \mathcal A_j^{{Y}}:=
 \widetilde{\mathcal G}_{\lambda_{|\Lambda|}}\circ\cdots\circ
 \widetilde{\mathcal G}_{\lambda_1}
 =\sum_{F\subseteq\Lambda}\mathcal W_F^{{Y}},
 \qquad
 \mathcal A_j=\Tr_{{Y}}\circ\mathcal A_j^{{Y}}
 =\sum_{F\subseteq\Lambda}\mathcal W_F.
 \label{eq:channel-expansion}
\end{equation}

We track how faults in $F$ propagate on the graph $G$ from Appendix~\ref{app:rounds}. For an extraction location $\lambda\in\Lambda_{\mathrm{ext}}$, follow its output wires forward through the ideal extraction circuit, including both output wires of any subsequent two-qubit gate reached and replacing each measured ancilla by its classical record vertex ${Y_a}$. Write $\lambda\rightsquigarrow x$ when this forward propagation reaches a terminal data qubit or record vertex $x$, and define the forward lightcones
\begin{equation}
 Q_\lambda^D=\{i\in V(G_D):\lambda\rightsquigarrow i\},
 \qquad
 Q_\lambda^{{Y}}=\{{Y_a}:\lambda\rightsquigarrow {Y_a}\}.
 \label{eq:physical-cones}
\end{equation}
For a physical correction location $\lambda\in\Lambda_{\mathrm{cor}}$ on data qubit $i$, set $Q_\lambda^D=\{i\}$ and $Q_\lambda^{{Y}}=\varnothing$. For any $\lambda\in\Lambda$ and $F\subseteq\Lambda$, define
\begin{equation}
 Q_\lambda=Q_\lambda^D\sqcup Q_\lambda^{{Y}},
 \qquad
 Q_F=\bigcup_{\lambda\in F}Q_\lambda,
 \qquad
 Q_F^\tau=\bigcup_{\lambda\in F}Q_\lambda^\tau
 \quad(\tau\in\{D,{Y}\}).
 \label{eq:physical-supports}
\end{equation}
Because the extraction circuit has constant depth $h$ and the code has bounded check weight $w$ and qubit degree $v$, Lemma~\ref{lem:circuit-propagation} shows that there exist $O(1)$ constants $B,K_0,J_0$, depending only on $w,v,h$, such that every location $\lambda\in\Lambda$ satisfies
\begin{equation}
 \begin{gathered}
 G[Q_\lambda]\text{ is connected},\qquad
 G_D[Q_\lambda^D]\text{ is connected when nonempty},\\
 |Q_\lambda^D|\le B,\qquad |Q_\lambda|\le K_0,
 \qquad
 \sup_{x\in V(G)}\bigl|\{\lambda\in\Lambda:x\in Q_\lambda\}\bigr|\le J_0.
 \end{gathered}
 \label{eq:footprint-geometry}
\end{equation}
Notice that $Q_\lambda$ captures only propagation through the extraction circuit and single-qubit correction noise; the support of the decoder correction $C(y)$ is accounted for separately below.

Let $s_{\mathrm{out}}\in\im\sigma$ denote the ideal syndrome of the data error immediately after extraction. For a measurement record $y\in\F_2^m$, the syndrome error is $u:=y+s_{\mathrm{out}}\in\F_2^m$. In the ideal extraction circuit, $u=0$, so a nonzero bit $u_a$ can occur only if a fault lies in the backward lightcone of check $a$, obtained by tracing all circuit wires incident to $\supp S_a\cup\{{Y_a}\}$ backward to the start of the cycle. Since $h,w,v=O(1)$, each check's backward lightcone contains at most $\nu_S$ circuit locations and intersects the backward lightcones of at most $\chi_S$ checks {(including itself)}, where
\begin{equation}
 \nu_S=O(1),\qquad \chi_S=O(1)
 \label{eq:parity-cone-constants}
\end{equation}
depend only on $w,v,h$ and are independent of $n$.

To decompose the compressed channel $\mathcal A_{j,\mathrm{res}}$ into $\id_L\otimes{\mathcal{S}_j}+\mathcal B_j$ as in Lemma~\ref{lem:composition}, we identify which terms in $\mathcal W_F^{{Y}}$ can act nontrivially on $\cH_L$. Decompose $\mathcal W_F^{{Y}}$ into blocks labeled by input syndromes $s,s'\in\im\sigma$, output syndromes ${\tilde s,\tilde s'}\in\im\sigma$, and a classical measurement record $y\in\F_2^m$:
\begin{equation}
 X\longmapsto
 (\Pi_{{\tilde s}}\otimes\langle y|)\,
 \mathcal W_F^{{Y}}(\Pi_sX\Pi_{s'})\,
 (\Pi_{{\tilde s'}}\otimes|y\rangle),
 \label{eq:syndrome-record-block}
\end{equation}
and call a block nonzero if this map is not identically zero. Note that the two sides of the operator $X$ may have different syndrome labels $s,s'$ and ${\tilde s,\tilde s'}$, but share the same classical record $y$ and hence the same decoder correction $C(y)$. In a Pauli expansion of $\mathcal W_F^{{Y}}$ (Lemma~\ref{lem:circuit-propagation}), the action on the left side from sector $s$ to sector ${\tilde s}$ is carried by a propagated extraction Pauli $E_{\mathrm{ext}}$ and a correction-noise Pauli $E_{\mathrm{cor}}$, both supported in $Q_F^D$. By Eq.~\eqref{eq:syndrome-coordinates}, the resulting operator on $\cH_L$ is $V_{\mathrm{enc}}^\dagger L_DV_{\mathrm{enc}}$, where
\begin{equation}
 L_D=M({\tilde s})^\dagger E_{\mathrm{cor}}C(y)E_{\mathrm{ext}}M(s),
 \qquad \sigma(L_D)=0,
 \label{eq:component-logical-pauli}
\end{equation}
and analogously on the right side with $s',{\tilde s'}$. Both zero-syndrome Pauli operators are supported in the data vertices of
\begin{equation}
 \begin{aligned}
 \mathcal R_F={}&Q_F\cup\supp M(s)\cup\supp M(s')\\
 &\cup\supp M({\tilde s})\cup\supp M({\tilde s'})\cup\supp C(y).
 \end{aligned}
 \label{eq:component-carrier}
\end{equation}
Let $G_{\mathrm c}$ be a bounded-degree supergraph of $G$ on the same vertex set $V(G)$, and refer to the connected components of $G_{\mathrm c}[\mathcal R_F]$ as components of $\mathcal R_F$. Since every check support $\supp S_a$ is a clique in $G_{\mathrm c}$, no check meets two distinct components of $\mathcal R_F$, so the restriction of either zero-syndrome Pauli operator to each component also has zero syndrome. On any component with fewer than $d$ vertices, this restriction has weight less than $d$ and is therefore a stabilizer up to phase, acting as a scalar on the code space.

Blocks whose support $\mathcal R_F$ has only components of size less than $d$ therefore contribute solely to $\id_L\otimes{\mathcal{S}_j}$, while only blocks containing a component of size at least $d$ contribute to $\mathcal B_j$. For any $F\subseteq\Lambda$ and any nonzero block of $\mathcal W_F^{{Y}}$ whose four syndrome labels $r\in\{s,s',{\tilde s,\tilde s'}\}$ lie in $P_a$, a sufficient condition to suppress these large components is that every component $K$ of $\mathcal R_F$ with $|K|\ge d$ satisfies
\begin{equation}
 |Q_F\cap K|\ge\eta|K|,
 \qquad \eta>0,
 \label{eq:component-physical-density}
\end{equation}
with $\eta$ independent of $n$, the block, and $F$. For any compatible family of such components, meaning pairwise disjoint components with no edge of $G_{\mathrm c}$ joining them, let $W$ be their union and set $\Lambda_W=\{\lambda\in\Lambda:Q_\lambda\cap W\ne\varnothing\}$. Summing Eq.~\eqref{eq:component-physical-density} over the family and using $|Q_\lambda|\le K_0$ yields
\begin{equation}
 K_0|F\cap\Lambda_W|\ge |Q_F\cap W|\ge\eta|W|,
 \label{eq:density-to-charge}
\end{equation}
so the number of fault locations meeting $W$ satisfies
\begin{equation}
 |F\cap\Lambda_W|\ge\alpha_*|W|,
 \qquad \alpha_*=\eta/K_0.
 \label{eq:component-charge}
\end{equation}
Requiring Eq.~\eqref{eq:component-charge} for every such block and compatible family ensures that large components of $\mathcal R_F$ are accompanied by a proportional number of circuit faults in $F$ and are therefore exponentially suppressed in $p$ upon resummation.

Finally, the residual projectors in Eq.~\eqref{eq:sparse-projector} are used at three stages of a QEC cycle with parameters $c<a<b$. The range of $P_a$ is the residual subspace maintained between cycles. Within a cycle, the larger subspace $P_b$ accommodates additional data errors introduced during syndrome extraction, while the smaller subspace $P_c$ leaves a margin for faults in the subsequent physical Pauli correction to return the state to $P_a$. To bound the escape error $r_j$ in Eq.~\eqref{eq:escape-diamond}, the ideal decoder correction $C(y)$ must map extracted states from $P_b$ into $P_c$ whenever the syndrome error $u=y+s_{\mathrm{out}}$ has small closeness weight. Separately, to bound the logical error $\delta_j$ in Eq.~\eqref{eq:good-good-remainder}, the decoder must satisfy the fault-location count in Eq.~\eqref{eq:component-charge} for all large components with inputs and outputs in $P_a$.

\begin{proposition}
\label{prop:sparse-criterion}
Consider the extraction circuit of Appendix~\ref{app:rounds} under the local noise model in Eq.~\eqref{eq:appendix-local-noise}. Let $\ell\ge1$ be an integer and $d$ the code distance, with $\ell,d\ge{\zeta}\log n$ for all sufficiently large $n$ and a constant ${\zeta}>0$. Choose constants $a,b,c,q\in(0,1)$ independent of $n$ satisfying
\begin{equation}
 \frac{b}{3+4b}>a,\qquad \frac{a}{3+4a}>c.
 \label{eq:sparse-radii}
\end{equation}
Assume that the following two conditions hold in every QEC cycle:
\begin{enumerate}
\item For every ideal syndrome $s_{\mathrm{out}}\in\im\sigma$ and measurement record $y\in\F_2^m$, whenever
\begin{equation}
 \|M(s_{\mathrm{out}})\|_\ell^{G_D}\le b\ell,\qquad
 \|y+s_{\mathrm{out}}\|_{v\ell}^{G_S}\le qv\ell,
 \label{eq:criterion-contraction}
\end{equation}
the ideal decoder correction $C(y)$ maps $\Pi_{s_{\mathrm{out}}}\cH_D$ into $P_c\cH_D$, meaning $\|M(s_{\mathrm{out}}+\sigma(C(y)))\|_\ell^{G_D}\le c\ell$.
\item For every $F\subseteq\Lambda$ and every nonzero block of $\mathcal W_F^{{Y}}$ with input and output syndromes $s,s',{\tilde s,\tilde s'}$ in $P_a$, Eq.~\eqref{eq:component-charge} holds for every compatible family of components of $\mathcal R_F$ of size at least $d$, with a constant $\alpha_*>0$ independent of $n$, $F$, the syndrome labels, and $y$.
\end{enumerate}

Set
\begin{equation}
 \vartheta_1=\frac{b}{3+4b}-a,\qquad
 \vartheta_2=\frac{a}{3+4a}-c,\qquad
 \nu_*=\min\left\{\frac{\vartheta_1}{B},\vartheta_2,\frac{qv}{\chi_S}\right\}>0.
 \label{eq:noise-exponent}
\end{equation}
Then there exist constants $C,K,\bar p>0$, independent of $n,\ell,d,j,T$ and the local noise channels, such that with $P=UP_aU^\dagger$, each QEC cycle admits a decomposition as in Lemma~\ref{lem:composition} satisfying, for $0\le p\le\bar p$ and all sufficiently large $n$,
\begin{equation}
 \begin{aligned}
 r_j(p)&\le\min\bigl\{2,C\sqrt n(Kp^{\nu_*/2})^\ell\bigr\},\\
 \delta_j(p)&\le Cn(Kp^{\alpha_*})^d,
 \end{aligned}
 \label{eq:separate-cycle-bounds}
\end{equation}
and hence
\begin{equation}
 \varepsilon_j(p):=\delta_j(p)+r_j(p)
 \le Cn\left[(Kp^{\nu_*/2})^\ell
                  +(Kp^{\alpha_*})^d\right].
 \label{eq:sparse-one-cycle-p}
\end{equation}
Consequently, for every integer $T\ge0$,
\begin{equation}
 \frac12\norm{\cL_T-\id_L}_\diamond
 \le\min\left\{1,CTn\left[(Kp^{\nu_*/2})^\ell
                              +(Kp^{\alpha_*})^d\right]\right\},
 \label{eq:sparse-cptp-p}
\end{equation}
and there is a threshold $p_*\in(0,\bar p]$ independent of $n$ and $T$ such that for $0\le p\le p_*$,
\begin{equation}
 \frac12\norm{\cL_T-\id_L}_\diamond
 \le\min\left\{1,CTn\left[
 \left(\frac p{p_*}\right)^{\nu_*\ell/2}
 +\left(\frac p{p_*}\right)^{\alpha_*d}\right]\right\}.
 \label{eq:sparse-cptp-result}
\end{equation}
\end{proposition}

The factor $1/2$ in the exponent $\nu_*/2$ of $r_j(p)$ arises in Lemma~\ref{lem:escape} when converting bounds on population leakage into a bound in the diamond norm that also controls coherent cross terms between $P_a\cH_D$ and its orthogonal complement. By contrast, the exponent $\alpha_*$ in $\delta_j(p)$ comes directly from the lower bound on $|F\cap\Lambda_W|$ in Eq.~\eqref{eq:component-charge}, whose contributions are resummed in Lemma~\ref{lem:components}.

Proposition~\ref{prop:sparse-criterion} is the central technical result of this work. It reduces the multi-cycle threshold problem under general CPTP circuit noise, including coherent errors, to two purely deterministic properties of the classical decoder on Pauli syndromes: contraction of closeness weight in Condition~1 and the lower bound on fault locations in large components in Condition~2. Once these two deterministic conditions are verified for a given code family and decoder, Proposition~\ref{prop:sparse-criterion} handles all circuit fault propagation, coherent cross terms, and multi-cycle channel composition. We prove Proposition~\ref{prop:sparse-criterion} in Appendix~\ref{app:criterion-proof}. For the shadow decoder under linear confinement in Theorem~\ref{thm:confinement}, Condition~2 follows directly from the closeness bound on the decoder output and Condition~1 follows from linear confinement, as shown in Appendix~\ref{app:confinement}. For decoders implemented by a constant number of local update layers in Theorem~\ref{thm:three}, Theorem~\ref{thm:local-transfer} in Appendix~\ref{app:local-proof} shows that locality automatically implies Condition~2, leaving only Condition~1 to be verified for quantum expander codes, quantum Tanner codes, and {asymptotically good qLTCs} in Appendices~\ref{app:expander}--\ref{app:qltc}.

\section{Linear confinement and proof of Theorem~\ref{thm:confinement}}
\label{app:sparse-proof}
\label{app:confinement}

In this appendix, we prove Theorem~\ref{thm:confinement} by showing that the closeness-weight shadow decoder of Ref.~\cite{Quintavalle2020} satisfies Conditions~1 and 2 of Proposition~\ref{prop:sparse-criterion}. Consider a qLDPC code with distance $d$ that satisfies linear confinement up to scale $t=t(n)>0$, meaning that there is a constant $\kappa>0$ independent of $n$ and $T$ such that every Pauli operator $E\in\mathcal P_n$ satisfies
\begin{equation}
 |E|_\sigma\le t\quad\Longrightarrow\quad
 |E|_\sigma\le\kappa|\sigma(E)|,
 \label{eq:appendix-linear-confinement}
\end{equation}
where both $t$ and $d$ grow as $\Omega(\log n)$.

For all sufficiently large $n$, we fix the closeness-weight scale to be the positive integer $\ell=\min\{\lfloor t\rfloor,d-1\}$, which satisfies $\ell\le t$ and $\ell<d$. Given a measurement record $y\in\F_2^m$, the closeness-weight shadow decoder outputs a Pauli correction $C(y)\in\mathcal P_n$ via a two-step minimization on the graphs $G_S$ and $G_D$:
\begin{equation}
 \begin{aligned}
 \mathcal H&=\{\sigma(E):E\in\mathcal P_n,\ \|E\|_\ell^{G_D}\le\ell/32\},\\
 \widehat u(y)&\in\operatorname*{argmin}_{u\in\F_2^m:\,y+u\in\mathcal H}
                     \|u\|_{v\ell}^{G_S},\\
 C(y)&\in\operatorname*{argmin}_{E\in\mathcal P_n:\,\sigma(E)=y+\widehat u(y)}
                     \|E\|_\ell^{G_D}.
 \end{aligned}
 \label{eq:shadow-decoder}
\end{equation}
Here $\mathcal H$ is the set of syndromes of Pauli operators whose closeness weight on $G_D$ is at most $\ell/32$ (note that $0=\sigma(I)\in\mathcal H$, so $\mathcal H$ is nonempty). The decoder first finds $\widehat u(y)\in\F_2^m$ of minimum closeness weight on $G_S$ such that $y+\widehat u(y)\in\mathcal H$, and then chooses a Pauli correction $C(y)$ of minimum closeness weight on $G_D$ with syndrome $y+\widehat u(y)$. By the definition of $\mathcal H$, the repaired syndrome $y+\widehat u(y)$ is the syndrome of some Pauli operator with closeness weight at most $\ell/32$; since $C(y)$ minimizes $\|E\|_\ell^{G_D}$ over this syndrome class, it satisfies
\begin{equation}
 \|C(y)\|_\ell^{G_D}\le\frac{\ell}{32}
 \qquad\text{for all }y\in\F_2^m.
 \label{eq:shadow-command-bound}
\end{equation}

\begin{proof}[Proof of Theorem~\ref{thm:confinement}]
To apply Proposition~\ref{prop:sparse-criterion} at scale $\ell=\min\{\lfloor t\rfloor,d-1\}$, fix $b\in(0,1/32]$ and choose constants $a,{c_{\mathrm{res}}}\in(0,1)$ satisfying Eq.~\eqref{eq:sparse-radii} {(with $c_{\mathrm{res}}$ in place of $c$)}; the constant $1/32$ in Eq.~\eqref{eq:shadow-decoder} is simply chosen small enough that Lemma~\ref{lem:sparsification} applies below and $3(4a+1/32)<1$.

\emph{Verification of Condition~1.} Following Lemmas~5 and 6 of Ref.~\cite{Quintavalle2020}, we first show that $C(y)$ contracts the closeness weight of the residual error when $q$ in Eq.~\eqref{eq:criterion-contraction} is chosen sufficiently small. Suppose the ideal syndrome $s_{\mathrm{out}}\in\im\sigma$ and measurement record $y\in\F_2^m$ satisfy Eq.~\eqref{eq:criterion-contraction}, namely $\|M(s_{\mathrm{out}})\|_\ell^{G_D}\le b\ell$ and $\|u\|_{v\ell}^{G_S}\le qv\ell$ for the syndrome error $u=y+s_{\mathrm{out}}$. Since $b\le1/32$, we have $\|M(s_{\mathrm{out}})\|_\ell^{G_D}\le\ell/32$ and hence $y+u=s_{\mathrm{out}}\in\mathcal H$. The minimization in Eq.~\eqref{eq:shadow-decoder} therefore gives $\|\widehat u(y)\|_{v\ell}^{G_S}\le\|u\|_{v\ell}^{G_S}\le qv\ell$. After applying the correction $C(y)$, the residual Pauli operator $E=C(y)M(s_{\mathrm{out}})$ has syndrome $s':=\sigma(E)=s_{\mathrm{out}}+\sigma(C(y))=u+\widehat u(y)$. By subadditivity of closeness weight and Eq.~\eqref{eq:shadow-command-bound},
\begin{equation}
 \begin{aligned}
 \|s'\|_{v\ell}^{G_S}&\le\|u\|_{v\ell}^{G_S}+\|\widehat u(y)\|_{v\ell}^{G_S}\le 2qv\ell,\\
 \|E\|_\ell^{G_D}&\le\left(b+\frac1{32}\right)\ell\le\frac{\ell}{16}.
 \end{aligned}
 \label{eq:shadow-command-sector}
\end{equation}
Applying Lemma~\ref{lem:sparsification} to $E$ shows that the minimum-weight representative $M(s')$ of the residual syndrome $s'$ satisfies
\begin{equation}
 \|M(s')\|_\ell^{G_D}\le\frac{3/16}{1-4/16}\ell=\frac{\ell}{4}<\ell.
 \label{eq:shadow-sparsification}
\end{equation}

Because $\|M(s')\|_\ell^{G_D}<\ell\le t$, we can now bound $\|M(s')\|_\ell^{G_D}$ in terms of $\|s'\|_{v\ell}^{G_S}$ by applying linear confinement to each connected component $C_i$ of $G_D[\supp M(s')]$ as in Lemma~5 of Ref.~\cite{Quintavalle2020}. Indeed, Eq.~\eqref{eq:shadow-sparsification} implies $|C_i|<\ell\le t$ for every $i$ (otherwise $G_D[C_i]$ would contain a connected $\ell$-vertex subset). Moreover, since each check support is a clique in $G_D$, no check intersects two distinct components $C_i$, so the syndrome supports $\supp\sigma(F_i)$ of the restrictions $F_i=M(s')|_{C_i}$ are disjoint subsets of $\supp s'$, and each $F_i$ has minimum weight for $\sigma(F_i)$. Linear confinement~\eqref{eq:appendix-linear-confinement} therefore gives
\begin{equation}
 |F_i|=|F_i|_\sigma<\ell\le t,
 \qquad |F_i|\le\kappa|\sigma(F_i)|.
 \label{eq:shadow-component-confinement}
\end{equation}
To bound $|\supp M(s')\cap K|$ on any connected subset $K\subseteq V(G_D)$ with $1\le|K|\le\ell$, let $K_+$ be the union of $K$ with all components $C_i$ meeting $K$, and let $f=\sum_{C_i\cap K\ne\varnothing}|F_i|\ge|\supp M(s')\cap K|$. When $f>0$, the set $N\subseteq V(G_S)$ of checks meeting $K_+$ is connected in $G_S$ with $|N|\le v|K_+|\le v(\ell+f)$, and contains $\supp\sigma(F_i)$ for every component $C_i$ meeting $K$. Summing Eq.~\eqref{eq:shadow-component-confinement} over these components and applying the covering bound~\eqref{eq:closeness-cover} to $N$ in $G_S$ with $\|s'\|_{v\ell}^{G_S}\le 2qv\ell$ gives
\begin{equation}
 f\le\kappa|\supp s'\cap N|
  \le\kappa\left(\frac{2|N|}{v\ell}+1\right)\|s'\|_{v\ell}^{G_S}
  \le 2\kappa vq(3\ell+2f).
 \label{eq:shadow-patch-confinement}
\end{equation}
Solving for $f$ and taking the maximum over $K$ yields
\begin{equation}
 \|M(s_{\mathrm{out}}+\sigma(C(y)))\|_\ell^{G_D}
 =\|M(s')\|_\ell^{G_D}
 \le\frac{6\kappa vq}{1-4\kappa vq}\ell
 \le {c_{\mathrm{res}}}\ell
 \label{eq:sparse-confinement}
\end{equation}
upon choosing $q\in(0,1)$ small enough that $4\kappa vq<1$ and $6\kappa vq/(1-4\kappa vq)\le {c_{\mathrm{res}}}$. This verifies Condition~1 of Proposition~\ref{prop:sparse-criterion}.

\emph{Verification of Condition~2.} We set $G_{\mathrm c}=G$ in Eq.~\eqref{eq:component-carrier} and show that in any nonzero block of $\mathcal W_F^{{Y}}$ with input and output syndromes $s,s',{\tilde s,\tilde s'}$ in $P_a$, every connected component $K$ of $G[\mathcal R_F]$ of size $|K|\ge d>\ell$ contains a proportional number of vertices from the fault support $Q_F$. By Eq.~\eqref{eq:component-carrier}, any vertex of $K\setminus Q_F$ must be a data vertex in $K_D:=K\cap V(G_D)$ belonging to one of the four residual supports $\supp M(r)$ ($r\in\{s,s',{\tilde s,\tilde s'}\}$) or to the correction support $\supp C(y)$. Whenever $K_D\ne\varnothing$, the induced subgraph $G_D[K_D]$ is connected, because each two-step segment of a path in $G[K]$ passing through a record vertex ${Y_a}$ can be replaced by an edge of the clique $G_D[\supp S_a]$. Applying the covering bound~\eqref{eq:closeness-cover} on $G_D[K_D]$ to the four residual representatives (each of closeness weight at most $a\ell$) and to $C(y)$ (of closeness weight at most $\ell/32$ by Eq.~\eqref{eq:shadow-command-bound}) gives
\begin{equation}
 |K\setminus Q_F|
 \le\left(4a+\frac1{32}\right)\left(\frac{2|K_D|}{\ell}+1\right)\ell
       \le3\left(4a+\frac1{32}\right)|K|,
 \label{eq:shadow-nonphysical-support}
\end{equation}
where we used $|K_D|\le|K|$ and $\ell<d\le|K|$ (and Eq.~\eqref{eq:shadow-nonphysical-support} holds trivially if $K_D=\varnothing$). Consequently, the fault support $Q_F$ occupies at least a constant fraction of $K$:
\begin{equation}
 |Q_F\cap K|\ge\eta|K|,\qquad
 \eta=1-3\left(4a+\frac1{32}\right)>0,
 \label{eq:shadow-physical-density}
\end{equation}
where $\eta>0$ follows from $a<b/(3+4b)<b\le1/32$. By Eqs.~\eqref{eq:density-to-charge} and \eqref{eq:component-charge}, any compatible family of components of $\mathcal R_F$ of size at least $d$ with union $W$ therefore satisfies
\begin{equation}
 |F\cap\Lambda_W|\ge\alpha_*|W|,\qquad
 \alpha_*=\frac{\eta}{K_0}>0,
 \label{eq:shadow-family-charge}
\end{equation}
which verifies Condition~2 of Proposition~\ref{prop:sparse-criterion}.

With Conditions~1 and 2 verified, we now apply Proposition~\ref{prop:sparse-criterion}. Since $t,d=\Omega(\log n)$, there is a constant $\tau>0$ such that $\ell=\min\{\lfloor t\rfloor,d-1\}\ge\frac12\min(t,d)\ge\frac{\tau}{2}\log n$ and $d\ge\tau\log n$ for all sufficiently large $n$. Proposition~\ref{prop:sparse-criterion} therefore gives constants $C,p_*>0$ independent of $n$ and $T$ such that for all $0\le p\le p_*$,
\begin{equation}
 \frac12\norm{\cL_T-\id_L}_\diamond
 \le\min\left\{1,CTn\left[
 \left(\frac p{p_*}\right)^{\nu_*\ell/2}
 +\left(\frac p{p_*}\right)^{\alpha_*d}\right]\right\}.
 \label{eq:shadow-separate-bound}
\end{equation}
Using $\ell\ge\frac12\min(t,d)$, $d\ge\min(t,d)$, and $0\le p/p_*\le 1$, both terms in brackets are bounded by $(p/p_*)^{c\min(t,d)}$ with $c=\min\{\nu_*/4,\alpha_*\}>0$. Absorbing the factor of $2$ into $C$ yields Eq.~\eqref{eq:confinement-bound}.
\end{proof}

\section{Local decoders and proof of Theorem~\ref{thm:three}}

In this appendix, we prove Theorem~\ref{thm:three} for quantum expander codes, quantum Tanner codes, and {asymptotically good qLTCs} under their respective constant-depth parallel decoders. In Appendix~\ref{app:local-proof}, we prove that any deterministic classical decoder implemented by a constant number of local update layers automatically satisfies Condition~2 of Proposition~\ref{prop:sparse-criterion} at any scale $\ell\le O(d)$ (Theorem~\ref{thm:local-transfer}). For all three code families, Theorem~\ref{thm:local-transfer} reduces the threshold proof to verifying the contraction of closeness weight in Condition~1. We then verify Condition~1 at scale $\ell=\Theta(\sqrt n)$ for quantum expander codes in Appendix~\ref{app:expander}, and at scale $\ell=n$ for quantum Tanner codes and {good qLTCs} in Appendices~\ref{app:tanner} and \ref{app:qltc}.

\subsection{Local decoders with a constant number of update layers}
\label{sec:local}
\label{app:local-proof}

Condition~2 of Proposition~\ref{prop:sparse-criterion} requires bounding the support of the decoder correction $C(y)$ inside every large connected component of $\mathcal R_F$. Here we show that Condition~2 holds automatically whenever the classical decoder computes $C(y)$ using a constant number of local update layers on the code graphs. Intuitively, a local algorithm with a constant number of layers propagates syndrome information only within a bounded graph distance ${R_{\mathrm{dec}}}=O(1)$, which confines $\supp C(y)$ to the neighborhood $N_{{R_{\mathrm{dec}}}}^G(\supp M(s)\cup Q_F)$ of radius ${R_{\mathrm{dec}}}$ and forces every large component of $\mathcal R_F$ to contain a proportional number of faults from $Q_F$.

Specifically, we consider deterministic classical decoders that compute $C(y)$ from the measured record $y\in\F_2^m$ in $h_{\mathrm{dec}}=O(1)$ parallel update layers, with $h_{\mathrm{dec}}$ independent of $n$ and $T$. Each classical working register is associated with a nonempty subset of data qubits of $O(1)$ size, with each data qubit belonging to $O(1)$ such subsets; in particular, the input register for check $a$ is associated with $\supp S_a$ and the output register for data qubit $i$ is associated with $\{i\}$. In each layer, every local update reads and modifies only registers whose associated data sets have union of diameter at most $r_0=O(1)$ in $G_D$.

For any graph $G'$, vertex subset $S\subseteq V(G')$, and integer ${r}\ge1$, define the neighborhood $N_{{r}}^{G'}(S)$ of radius ${r}$ and the power graph $(G')^{{r}}$ by
\begin{equation}
 \begin{aligned}
 N_{{r}}^{G'}(S)&=\{x\in V(G'):\exists z\in S,\ \operatorname{dist}_{G'}(x,z)\le {r}\},\\
 V((G')^{{r}})&=V(G'),\\
 E((G')^{{r}})&=\{\{x,z\}:x,z\in V(G'),\ 1\le\operatorname{dist}_{G'}(x,z)\le {r}\}.
 \end{aligned}
 \label{eq:graph-neighborhood-power}
\end{equation}

\begin{lemma}
\label{lem:local-command-propagation}
For any deterministic local decoder as above, there is a constant $R_0=O(1)$ independent of $n$ and $T$ such that every $y,u\in\F_2^m$ satisfies
\begin{equation}
 \supp\!\left[C(y+u)C(y)^\dagger\right]
 \subseteq N_{R_0}^{G}(\supp u).
 \label{eq:local-command-difference}
\end{equation}
If in addition $C(0)=I$, there is a constant ${R_{\mathrm{dec}}}=R_0+1=O(1)$ such that on either side of any nonzero Pauli contribution to $\mathcal W_F^{{Y}}$ with input syndrome $s$ and measured record $y$,
\begin{equation}
 \supp C(y)\subseteq
 N_{{R_{\mathrm{dec}}}}^{G}\!\left(\supp M(s)\cup Q_F\right).
 \label{eq:local-command-support}
\end{equation}
\end{lemma}
\begin{proof}
Because the decoder is deterministic, the output Pauli operator on a data qubit changes between inputs $y$ and $y+u$ only if at least one register in its backward dependency cone changes. A dependency path from an input record vertex ${Y_a}\in\supp u$ to an affected output qubit steps from ${Y_a}$ to a data qubit in $\supp S_a$ and then traverses at most $h_{\mathrm{dec}}$ local updates, each of diameter at most $r_0$ in $G_D$. Every affected output qubit therefore lies within distance $R_0:=1+(h_{\mathrm{dec}}+1)r_0$ of $\supp u$ in $G$, proving Eq.~\eqref{eq:local-command-difference}.

For any nonzero Pauli contribution to $\mathcal W_F^{{Y}}$ with input syndrome $s$ and measured record $y$, Lemma~\ref{lem:circuit-propagation} shows that $y$ differs from $s=\sigma(M(s))$ only on $Q_F^{{Y}}$. Each nonzero bit of $s=\sigma(M(s))$ corresponds to a check $S_a$ meeting $\supp M(s)$, so its record vertex ${Y_a}$ lies in $N_1^G(\supp M(s))$ and hence
\begin{equation}
 \supp y\subseteq
 N_1^{G}(\supp M(s))\cup Q_F^{{Y}}.
\end{equation}
Applying Eq.~\eqref{eq:local-command-difference} to $0$ and $y$ with $C(0)=I$ yields Eq.~\eqref{eq:local-command-support} with ${R_{\mathrm{dec}}}=R_0+1$.
\end{proof}

\begin{lemma}
\label{lem:local-graph}
For the radius ${R_{\mathrm{dec}}}$ in Lemma~\ref{lem:local-command-propagation}, set $G_{\mathrm c}=G^{{R_{\mathrm{dec}}}}$ and choose a constant $L=O(1)$ independent of $n$ and $T$ such that
\begin{equation}
 \max_{x\in V(G)}\bigl|N_{{R_{\mathrm{dec}}}}^{G}(\{x\})\bigr|\le L.
 \label{eq:local-carrier-graph}
\end{equation}
Then $G_{\mathrm c}$ has maximum degree at most $L-1$, and the sets $Q_\lambda$ remain connected in $G_{\mathrm c}$ with $|Q_\lambda|\le K_0$ and vertex incidence at most $J_0$. Moreover, for every $G_{\mathrm c}$-connected set $K\subseteq V(G_{\mathrm c})$ and every data subset $S\subseteq V(G_D)$ with $\|S\|_\ell^{G_D}\le a\ell$,
\begin{equation}
 |S\cap K|\le a(2L|K|+\ell).
 \label{eq:local-closeness-transfer}
\end{equation}
\end{lemma}
\begin{proof}
Since $G$ has bounded degree and ${R_{\mathrm{dec}}}=O(1)$, its balls of radius ${R_{\mathrm{dec}}}$ have uniformly bounded size $L=O(1)$, and adding edges to form $G_{\mathrm c}=G^{{R_{\mathrm{dec}}}}$ preserves the connectedness, size, and vertex incidence of each $Q_\lambda$.

For any $G_{\mathrm c}$-connected set $K$, each edge of a spanning tree of $G_{\mathrm c}[K]$ corresponds to a path of length at most ${R_{\mathrm{dec}}}$ in $G$, so $N_{{R_{\mathrm{dec}}}}^G(K)$ is connected in $G$ and has size at most $L|K|$. Its data part $K_D:=N_{{R_{\mathrm{dec}}}}^G(K)\cap V(G_D)$ is connected in $G_D$ whenever nonempty, because any two-step path in $G$ through a record vertex ${Y_a}$ connects two data qubits in the check clique $\supp S_a$ of $G_D$. Since $S\cap K\subseteq S\cap K_D$ and $|K_D|\le L|K|$, applying Eq.~\eqref{eq:closeness-cover} to $K_D$ in $G_D$ gives Eq.~\eqref{eq:local-closeness-transfer}.
\end{proof}

\begin{theorem}
\label{thm:local-transfer}
Consider the extraction circuit of Appendix~\ref{app:rounds} under the local noise model in Eq.~\eqref{eq:appendix-local-noise}, and a noiseless deterministic local decoder as above with $C(0)=I$. Let $\ell\ge1$ be an integer with $\ell\ge{\zeta}\log n$ for a constant ${\zeta}>0$, and let ${R_{\mathrm{dec}}},L=O(1)$ be the constants in Lemmas~\ref{lem:local-command-propagation} and \ref{lem:local-graph}. Choose constants $a,b,c,q\in(0,1)$ independent of $n$ and $T$ satisfying Eq.~\eqref{eq:sparse-radii} and
\begin{equation}
 2(L+4)a\left(2L+\frac{\ell}{d}\right)\le1.
 \label{eq:local-radius}
\end{equation}
Suppose that for every ideal syndrome $s_{\mathrm{out}}\in\im\sigma$ and measurement record $y\in\F_2^m$, the ideal correction $C(y)$ satisfies Condition~1 of Proposition~\ref{prop:sparse-criterion}:
\begin{equation}
 \|M(s_{\mathrm{out}})\|_\ell^{G_D}\le b\ell,\quad
 \|y+s_{\mathrm{out}}\|_{v\ell}^{G_S}\le qv\ell
 \quad\Longrightarrow\quad
 \|M(s_{\mathrm{out}}+\sigma(C(y)))\|_\ell^{G_D}\le c\ell.
 \label{eq:local-closeness-contract}
\end{equation}
Then the conclusions of Proposition~\ref{prop:sparse-criterion} hold with $\alpha_*=1/[2K_0(L+1)]$ and $\nu_*$ given by Eq.~\eqref{eq:noise-exponent}. In particular, there exist constants $C,K,\bar p>0$ and a threshold $p_*\in(0,\bar p]$, independent of $n,T$ and the local noise channels, such that
\begin{equation}
 \frac12\|\cL_T-\id_L\|_\diamond
 \le\min\left\{1,CTn\left[
 (Kp^{\nu_*/2})^\ell
 +(Kp^{\alpha_*})^d\right]\right\},
 \qquad 0\le p\le\bar p,
 \label{eq:local-cptp-bound}
\end{equation}
and Eq.~\eqref{eq:sparse-cptp-result} holds for every integer $T\ge0$ and all sufficiently large $n$.
\end{theorem}
\begin{proof}
Equation~\eqref{eq:local-closeness-contract} is Condition~1 of Proposition~\ref{prop:sparse-criterion}, and Eq.~\eqref{eq:local-radius} implies $d\ge2(L+4)a\ell=\Omega(\log n)$. By Lemma~\ref{lem:local-graph}, the graph $G_{\mathrm c}=G^{{R_{\mathrm{dec}}}}$ has bounded degree while preserving the connectedness, size, and incidence bounds of $Q_\lambda$. It remains to verify Condition~2 of Proposition~\ref{prop:sparse-criterion}.

Consider any $F\subseteq\Lambda$ and any nonzero block of $\mathcal W_F^{{Y}}$ whose four syndrome labels $s,s',{\tilde s,\tilde s'}$ lie in $P_a$, with shared record $y$, and let $K$ be a connected component of $G_{\mathrm c}[\mathcal R_F]$ with $|K|\ge d$. By Eq.~\eqref{eq:local-command-support}, each qubit in $\supp C(y)\cap K$ lies within distance ${R_{\mathrm{dec}}}$ in $G$ of some vertex in $\supp M(s)\cup Q_F$. That vertex belongs to $\mathcal R_F$ and either coincides
with the qubit in $\supp C(y)\cap K$ or is adjacent to it in $G_{\mathrm c}=G^{{R_{\mathrm{dec}}}}$. Hence it also lies in the connected
component $K$. Since each ball of radius ${R_{\mathrm{dec}}}$ in $G$ contains at most $L$ vertices,
\begin{equation}
 |\supp C(y)\cap K|
 \le L\bigl(|\supp M(s)\cap K|+|Q_F\cap K|\bigr).
\end{equation}
Taking the union over the sets defining $\mathcal R_F$ in Eq.~\eqref{eq:component-carrier} and applying Eq.~\eqref{eq:local-closeness-transfer} to the four representatives $M(s),M(s'),M({\tilde s}),M({\tilde s'})$, each of closeness weight at most $a\ell$, gives
\begin{equation}
 \begin{aligned}
 |K|\le{}&(L+1)|Q_F\cap K|+(L+1)|\supp M(s)\cap K|\\
         &+|\supp M(s')\cap K|+|\supp M({\tilde s})\cap K|
          +|\supp M({\tilde s'})\cap K|\\
 \le{}&(L+1)|Q_F\cap K|+(L+4)a(2L|K|+\ell).
 \end{aligned}
 \label{eq:local-component-size}
\end{equation}
Since $|K|\ge d$, Eq.~\eqref{eq:local-radius} implies
\begin{equation}
 (L+4)a(2L|K|+\ell)
 \le (L+4)a\left(2L+\frac{\ell}{d}\right)|K|
 \le\frac{|K|}{2},
\end{equation}
and hence
\begin{equation}
 |Q_F\cap K|\ge\frac{|K|}{2(L+1)}.
 \label{eq:local-physical-density}
\end{equation}
Summing Eq.~\eqref{eq:local-physical-density} over any compatible family of such components with union $W$ and using $|Q_\lambda|\le K_0$ yields
\begin{equation}
 K_0|F\cap\Lambda_W|\ge |Q_F\cap W|\ge\frac{|W|}{2(L+1)},
 \qquad \Lambda_W=\{\lambda\in\Lambda:Q_\lambda\cap W\ne\varnothing\},
 \label{eq:local-component-charge}
\end{equation}
which establishes Condition~2 of Proposition~\ref{prop:sparse-criterion} with $\alpha_*=1/[2K_0(L+1)]$. Proposition~\ref{prop:sparse-criterion} then gives Eqs.~\eqref{eq:local-cptp-bound} and \eqref{eq:sparse-cptp-result}.
\end{proof}

For CSS codes with linear distance $d\ge d_0n$ (such as the quantum Tanner codes and {good qLTCs} in Appendices~\ref{app:tanner} and \ref{app:qltc}), Condition~1 of Proposition~\ref{prop:sparse-criterion} can be verified at scale $\ell=n$ directly from contraction of the reduced weight in each CSS sector. For a Pauli operator $E$, recall that its reduced weight modulo stabilizers is $|E|_R=\min_{S\in\mathcal S}|ES|$. {Note that $|E|_\sigma\le|E|_R$ in general, with equality whenever $|E|_R<d/2$.} In a CSS code, an $X$ or $Z$ data error is represented by a binary vector $e\in\F_2^n$ with syndrome $He$, where the rows of $H$ are the checks of the opposite type, and $|e|_R$ is the minimum Hamming weight of $e+s$ over stabilizers $s$ of the same type. Suppose the $X$ and $Z$ sectors are decoded by deterministic local decoders $D$ with $D(0)=0$ such that for a target contraction factor $\theta>0$, there exist constants $\alpha,b_{\mathrm{dec}},\gamma>0$ and a constant number of update layers satisfying
\begin{equation}
 \red e+\alpha|u|\le b_{\mathrm{dec}}n
 \quad\Longrightarrow\quad
 \red{e+D(He+u)}\le\theta\red e+\gamma|u|
 \label{eq:contract}
\end{equation}
for every data error $e\in\F_2^n$ and syndrome error $u$. Adding a bounded number of edges if necessary so that $G_D$ and $G_S$ are connected while preserving bounded degree {(noting that $m\le vn$ since every nontrivial check acts on at least one data qubit)}, we have $\|E\|_n^{G_D}=|E|$ and $\|u\|_{vn}^{G_S}=|u|$ at scale $\ell=n$. Given the locality constants ${R_{\mathrm{dec}}},L$ determined by the number of update layers, choose $a,b,c\in(0,1)$ satisfying Eqs.~\eqref{eq:sparse-radii} and \eqref{eq:local-radius} with $\ell/d\le 1/d_0$ and $b\le b_{\mathrm{dec}}/2$. Choosing $\theta<c/(2b)$ in Eq.~\eqref{eq:contract} and $q\in(0,1)$ small enough that $\alpha qv\le b_{\mathrm{dec}}/2$ and $2(\theta b+\gamma qv)\le c$, any input with $|M(s_{\mathrm{out}})|\le bn$ and $|y+s_{\mathrm{out}}|\le qvn$ satisfies Eq.~\eqref{eq:contract} in both CSS sectors. Combining the minimum-weight representatives of the two corrected sectors gives a Pauli operator of syndrome $s_{\mathrm{out}}+\sigma(C(y))$ and weight at most $2(\theta b+\gamma qv)n\le cn$, so
\begin{equation}
 \|M(s_{\mathrm{out}}+\sigma(C(y)))\|_n^{G_D}
 =|M(s_{\mathrm{out}}+\sigma(C(y)))|\le cn.
 \label{eq:linear-residual-contraction}
\end{equation}
Thus Eq.~\eqref{eq:contract} with $\theta$ chosen sufficiently small implies Eq.~\eqref{eq:local-closeness-contract} at $\ell=n$, and Theorem~\ref{thm:local-transfer} yields a positive threshold $p_*$ below which $\frac12\|\cL_T-\id_L\|_\diamond\le\min\{1,CTn(p/p_*)^{{c_{\mathrm{lin}}}n}\}$ for ${c_{\mathrm{lin}}}=\min\{\nu_*/2,d_0\alpha_*\}>0$.

\subsection{Quantum expander codes}
\label{app:expander-spec}
\label{app:expander}

For quantum expander codes~\cite{TillichZemor2014, FawziGrospellierLeverrier2018}, the code distance scales as $d=\Theta(\sqrt n)$, so we apply Theorem~\ref{thm:local-transfer} at scale $\ell=\Theta(\sqrt n)$. We decode $X$ and $Z$ errors using a constant number of iterations of the parallel small-set-flip algorithm~\cite{FawziGrospellierLeverrier2018,Grospellier2019ConstantTime}. Because each iteration consists of a constant number of local update layers, Theorem~\ref{thm:local-transfer} automatically establishes Condition~2 of Proposition~\ref{prop:sparse-criterion}, leaving only Condition~1---contraction of the closeness weight at scale $\ell$---to be verified.

In Refs.~\cite{FawziGrospellierLeverrier2018,Grospellier2019ConstantTime}, it is shown that each iteration of parallel small-set flip reduces the syndrome weight by a constant factor whenever the total weight of the error and the flipped qubits is at most $R_E=\Theta(\sqrt n)$ (Proposition~\ref{prop:expander-cited}). In our setting, however, a residual error in $P_b$ only has closeness weight at most $b\ell$ at scale $\ell=\lfloor R_E\rfloor$, while its total weight across the code may be $\Theta(n)$. To establish Condition~1, we show in Proposition~\ref{prop:expander-density} that for any connected region $K$ of size at most $\ell$, the qubits flipped by the decoder that can affect $K$ are confined to a cluster of total size at most $\ell/2\le R_E$, on which Proposition~\ref{prop:expander-cited} directly applies.

\subsubsection{Code family and parallel small-set-flip decoder}

Let $H\in\F_2^{B\times A}$ be the binary parity-check matrix of a $(d_A,d_B)$-biregular bipartite graph on $A\sqcup B$ with $r=|B|/|A|=d_A/d_B<1$. Writing $\Gamma(S)$ for the set of neighbors of a vertex subset $S$, we assume that the graph is a two-sided $(\gamma,\delta)$-expander for constants $0<\delta<1/16$ and $\gamma>0$ independent of the blocklength:
\begin{equation}
\begin{aligned}
 |\Gamma(S_A)|&\ge(1-\delta)d_A|S_A|
 &&\text{for all }S_A\subseteq A\text{ with }|S_A|\le\gamma|A|,\\
 |\Gamma(S_B)|&\ge(1-\delta)d_B|S_B|
 &&\text{for all }S_B\subseteq B\text{ with }|S_B|\le\gamma|B|.
 \label{eq:expander-hypotheses}
\end{aligned}
\end{equation}
The hypergraph product code has $n=|A|^2+|B|^2$ data qubits indexed by $A^2\sqcup B^2$, and CSS check matrices
\begin{equation}
 H_Z=(I_A\otimes H,\ H^T\otimes I_B),\qquad
 H_X=(H\otimes I_A,\ I_B\otimes H^T),
 \label{eq:hgp}
\end{equation}
whose rows are indexed by $A\times B$ and $B\times A$, respectively. This code is qLDPC with check weight $w=d_A+d_B$, maximum qubit degree $v=2d_B$, and $m=2|A||B|\le n$ checks, and its number of logical qubits $k$ and distance $d$ satisfy
\begin{equation}
 k\ge(|A|-|B|)^2=\Theta(n),\qquad
 d>\gamma|B|=\Theta(\sqrt n).
 \label{eq:hgp-parameters}
\end{equation}

The $X$ and $Z$ sectors are decoded independently by the parallel small-set-flip decoder. Consider decoding $X$ errors (the $Z$-error sector is identical after exchanging $X$ and $Z$). We identify binary data vectors and $Z$-syndrome vectors with their supports and write $+$ for symmetric difference, and write $\sigma(E)=H_ZE$ for the $Z$-syndrome of an $X$ error $E$. Fix a constant $\beta\in(0,1-16\delta)$. A \textit{candidate flip} is a nonempty subset $F$ of the support of a single $X$ check satisfying
\begin{equation}
 |\sigma(F)|\ge\frac{d_A}{2}|F|,
 \label{eq:ssf-candidates}
\end{equation}
and $F$ is \textit{eligible} for the current syndrome record $y_{\mathrm{res}}$ if flipping $F$ reduces the syndrome weight by at least $\beta|\sigma(F)|$:
\begin{equation}
 |y_{\mathrm{res}}|-|y_{\mathrm{res}}+\sigma(F)|
       \ge\beta|\sigma(F)|.
 \label{eq:ssf-gain}
\end{equation}
We partition the $X$ checks into $\chi\le(d_B(d_A-1)+1)(d_A(d_B-1)+1)=O(1)$ color classes such that $X$ checks of the same color share no $Z$ checks, and fix an ordering of candidate flips at each $X$ check. Starting from zero correction and $y_{\mathrm{res}}$ equal to the measured $Z$-syndrome, one \textit{iteration} visits the $\chi$ color classes in $\chi$ parallel steps: at each step, every $X$ check of the current color simultaneously selects its first eligible flip $F$ (if any), adds $F$ to the accumulated correction, and updates $y_{\mathrm{res}}\leftarrow y_{\mathrm{res}}+\sigma(F)$. We run $j_0=O(1)$ iterations ($\chi j_0$ parallel steps in total), where $j_0$ is chosen below independently of $n$ and $T$, and combine the $X$- and $Z$-sector outputs into the Pauli correction $C(y)$. Since each iteration performs $\chi=O(1)$ parallel layers of constant-size local updates at $O(n)$ checks, the decoder takes $O(1)$ parallel time, $O(n)$ {sequential} time, and $O(n)$ memory per cycle.

\subsubsection{Syndrome contraction on errors of weight at most $R_E$}

Set the expansion scale $R_E$ and integer scale $\ell$ to be
\begin{equation}
 R_E=\frac{r^2\gamma}{\sqrt{1+r^2}}\sqrt n=r\gamma|B|<d,\qquad
 \ell=\lfloor R_E\rfloor=\Theta(\sqrt n).
 \label{eq:expander-constants}
\end{equation}
For any data error $E$ of reduced weight $|E|_R\le R_E$, the two-sided expansion in Eq.~\eqref{eq:expander-hypotheses} implies that its minimum-weight representative $E_R$ in the stabilizer coset violates a proportional number of checks:
\begin{equation}
 |\sigma(E_R)|\ge\frac{\beta_0d_A}{2}|E_R|,
 \qquad \beta_0=1-8\delta.
 \label{eq:e-reduced-syndrome}
\end{equation}
Furthermore, whenever the union of the initial error and the flipped qubits has weight at most $R_E$, each iteration of $\chi$ parallel steps contracts the syndrome weight by a constant factor $\eta<1$ up to the measurement error~\cite{FawziGrospellierLeverrier2018,Grospellier2019ConstantTime}:

\begin{proposition}
\label{prop:expander-cited}
In either CSS sector, let $E$ be a data error and ${u}$ a measurement error. Suppose parallel small-set flip is run for a finite number of steps on input record $\sigma(E)+{u}$ with accepted nonzero flips $F_1,F_2,\ldots$, and let $U=\supp E\cup\bigcup_iF_i$.
\begin{enumerate}
\item The total weight of the accepted flips satisfies
\begin{equation}
 \sum_i|F_i|\le\frac{2}{\beta d_A}(d_B|E|+|{u}|),
 \label{eq:e-source-support}
\end{equation}
and the same bound holds on any union $K$ of connected components of $G_D[U]$ with $(E,{u})$ replaced by $(E\cap K,{u}\cap\Gamma(K))$, where $\Gamma(K)$ is the set of checks of the opposite type meeting $K$.
\item If $|U|\le R_E$, then after $j$ iterations of $\chi$ parallel steps, the residual syndrome record $y_j$ satisfies
\begin{equation}
 |y_j|\le\eta^j|\sigma(E)+{u}|+c_S|{u}|,
 \label{eq:e-finite-contraction}
\end{equation}
where $\eta\in(0,1)$ and $c_S>0$ are constants depending only on $d_A,d_B,\delta,\beta,\chi$:
\begin{equation}
 \beta_1=1-16\delta,\qquad
 c_S=1+\frac{4\beta_0}{\beta_1-\beta},\qquad
 \eta=1-\frac{2\beta}{(1-\beta)d_Ad_B\chi(d_A+d_B)c_S}.
 \label{eq:e-source-constants}
\end{equation}
Both bounds hold for any choice of eligible flips at each check.
\end{enumerate}
\end{proposition}
\begin{proof}
Because checks of the same color share no syndrome checks, the parallel flips within each step can be ordered into a sequence of eligible single-check flips $F_i$. By Eqs.~\eqref{eq:ssf-candidates} and \eqref{eq:ssf-gain}, each flip $F_i$ reduces the syndrome weight by at least $\beta|\sigma(F_i)|\ge\frac12\beta d_A|F_i|$. Since the total syndrome reduction cannot exceed the initial syndrome weight $|\sigma(E)+{u}|\le d_B|E|+|{u}|$, summing over $i$ gives Eq.~\eqref{eq:e-source-support}. Moreover, each flip $F_i$ lies inside a single check support and hence within a single connected component of $G_D[U]$; since distinct components of $G_D[U]$ have disjoint syndrome neighborhoods, the same bound holds separately on any union of components.

When $|U|\le R_E$, the data error $E'$ at the start of iteration $j$ has weight $|E'|\le|U|\le R_E$. Decomposing the minimum-weight representative of $E'$ into candidate flips and choosing the color class with the largest syndrome weight yields a collection ${\mathcal F}$ of eligible flips (at most one per check, with disjoint syndromes) satisfying
\begin{equation}
 \sum_{F\in{\mathcal F}}|\sigma(F)|
 \ge\frac{\beta_1-\beta}{\beta_0(1-\beta)\chi(d_A+d_B)}
 \left(|\sigma(E')|-\frac{2\beta_0}{\beta_1-\beta}
                   |{u}\cap\sigma(E')|\right).
 \label{eq:e-sweep-candidates}
\end{equation}
Any flips accepted in earlier steps of the iteration together with the flips accepted at the step when this color class is visited reduce the syndrome weight $|y_{j-1}|$ by at least $\frac{\beta}{d_Ad_B}\sum_{F\in{\mathcal F}}|\sigma(F)|$. Using $|\sigma(E')|\ge|y_{j-1}|-|{u}|$ and $|{u}\cap\sigma(E')|\le|{u}|$, this implies that whenever $|y_{j-1}|\ge c_S|{u}|$, the iteration reduces the syndrome weight by at least $(1-\eta)|y_{j-1}|$. {Since $|y_j|$ is nonincreasing}, we have $|y_j|\le\max\{\eta|y_{j-1}|,c_S|{u}|\}$. Iterating over $j$ gives Eq.~\eqref{eq:e-finite-contraction}.
\end{proof}

\subsubsection{Contraction of the closeness weight and threshold proof}

We now show that running $j_0=O(1)$ iterations of parallel small-set flip contracts the closeness weight of the residual error at scale $\ell=\lfloor R_E\rfloor=\Theta(\sqrt n)$, verifying Condition~1 of Proposition~\ref{prop:sparse-criterion}.

\begin{proposition}
\label{prop:expander-density}
Let $\ell=\lfloor R_E\rfloor$ be as in Eq.~\eqref{eq:expander-constants}, and let $a,b,c\in(0,1)$ satisfy Eq.~\eqref{eq:sparse-radii} with $(2+\frac{4}{r\beta})b\le\frac1{20}$. For a sufficiently large constant number of iterations $j_0$ and sufficiently small $q\in(0,1)$, every ideal syndrome $s_{\mathrm{out}}\in\im\sigma$ and measurement record $y\in\F_2^m$ satisfying $\|M(s_{\mathrm{out}})\|_\ell^{G_D}\le b\ell$ and $\|y+s_{\mathrm{out}}\|_{v\ell}^{G_S}\le qv\ell$ obeys
\begin{equation}
 \|M(s_{\mathrm{out}}+\sigma(C(y)))\|_\ell^{G_D}\le c\ell.
 \label{eq:expander-density}
\end{equation}
\end{proposition}
\begin{proof}
Consider first a single CSS sector ($X$ or $Z$), and let $E$ and ${u}$ be the components of $M(s_{\mathrm{out}})$ and $y+s_{\mathrm{out}}$ in that sector, so that $\|E\|_\ell^{G_D}\le b\ell$ and $\|{u}\|_{v\ell}^{G_S}\le qv\ell$. Let $\widehat E$ be the sector correction after $j_0$ iterations, $F_i$ the accepted flips, $U=E\cup\bigcup_iF_i$, and ${E_{\mathrm{res}}}$ a minimum-weight error in that sector with the residual syndrome $\sigma(E+\widehat E)$.

To bound the closeness weight of ${E_{\mathrm{res}}}$, let $K\subseteq V(G_D)$ be any connected set with $1\le|K|\le\ell$ such that ${E_{\mathrm{res}}}\cap K\ne\varnothing$, and let $W$ be the union of all connected components of $U\cup {E_{\mathrm{res}}}$ in the power graph $G_D^2$ that intersect ${E_{\mathrm{res}}}\cap K$. Because the support of every check is a clique in $G_D$, each flip $F_i$ lies entirely inside or outside $W$, and no check of the opposite type meets both $W$ and $(U\cup {E_{\mathrm{res}}})\setminus W$. Consequently, $\sigma({E_{\mathrm{res}}}|_W)=\sigma((E+\widehat E)|_W)$, and minimality of $|{E_{\mathrm{res}}}|$ implies $|{E_{\mathrm{res}}}\cap W|\le|(E+\widehat E)\cap W|\le|E\cap W|+\sum_i|F_i\cap W|$. Moreover, $U\cap W$ is a union of connected components of $G_D[U]$, so Proposition~\ref{prop:expander-cited}(1) applies on $W$. Since $W\subseteq U\cup {E_{\mathrm{res}}}$, combining these two bounds with $d_B/d_A=1/r$ gives
\begin{equation}
\begin{aligned}
 |{E_{\mathrm{res}}}\cap W|&\le |E\cap W|+\sum_i|F_i\cap W|,\\
 |W|&\le\left(2+\frac{4}{r\beta}\right)|E\cap W|
             +\frac{4}{\beta d_A}|{u}\cap\Gamma(W)|.
 \label{eq:e-local-support}
\end{aligned}
\end{equation}

We next use the closeness weights of $E$ and ${u}$ to show that $|W|\le R_E$. Since every component of $G_D^2[W]$ intersects $K$, {extending a spanning tree of $G_D[K]$ to a spanning tree of $G_D^2[K\cup W]$} and inserting one intermediate data qubit in $G_D$ for each distance-2 edge produces a connected set in $G_D$ containing $K\cup W$ of size at most $\ell+2|W|$, while the check neighborhood of $K\cup W$ in $G_S$
is connected, has size at most $v(\ell+|W|)$,
and contains $\Gamma(W)$. Applying the covering bound~\eqref{eq:closeness-cover} to these two connected sets yields
\begin{equation}
 |E\cap W|\le b(3\ell+4|W|),\qquad
 |{u}\cap\Gamma(W)|\le qv(3\ell+2|W|).
 \label{eq:e-local-closeness}
\end{equation}
Taking $q\le\frac{\beta d_A}{80v}$ gives $z:=(2+\frac{4}{r\beta})b+\frac{4qv}{\beta d_A}\le\frac1{10}$. Substituting Eq.~\eqref{eq:e-local-closeness} into Eq.~\eqref{eq:e-local-support} then implies $|W|\le z(3\ell+4|W|)$, and hence
\begin{equation}
 |W|\le\frac{3z}{1-4z}\ell\le\frac{\ell}{2}\le R_E,
 \label{eq:e-local-smallness}
\end{equation}
together with
\begin{equation}
 |E\cap W|\le 5b\ell,\qquad
 |{u}\cap\Gamma(W)|\le 4qv\ell.
 \label{eq:e-local-inputs}
\end{equation}

Because $|W|\le R_E$, we can now apply Proposition~\ref{prop:expander-cited}(2) to the restriction of the algorithm to $W$. Any check whose support intersects $U\setminus W$ has support
at $G_D$-distance at least $2$ from $W$, so the syndrome of
any flip supported on that check is disjoint from $\Gamma(W)$. Thus, on the restricted input $E_W:=({E_{\mathrm{res}}}+\widehat E)|_W$ and ${u_W}:={u}\cap\Gamma(W)$ (which has initial syndrome $\sigma(E_W)+{u_W}=\sigma(E|_W)+{u_W}$), the flips $F_i$ supported in $W$ form $j_0$ iterations of parallel small-set flip with residual error ${E_{\mathrm{res}}}|_W$ and total support contained in $W$~\cite{FawziGrospellierLeverrier2018}. Since ${E_{\mathrm{res}}}|_W$ has minimum weight for its syndrome and $|{E_{\mathrm{res}}}\cap W|\le R_E$, combining Eq.~\eqref{eq:e-reduced-syndrome} with $|\sigma({E_{\mathrm{res}}}|_W)|\le{|y_{j_0}\cap\Gamma(W)|}+|{u_W}|$ and Proposition~\ref{prop:expander-cited}(2) on $W$ gives
\begin{equation}
\begin{aligned}
 |{E_{\mathrm{res}}}\cap K|\le|{E_{\mathrm{res}}}\cap W|
 &\le\frac{2}{\beta_0d_A}\bigl(\eta^{j_0}|\sigma(E|_W)+{u_W}|+(c_S+1)|{u_W}|\bigr)\\
 &\le\frac{2}{r\beta_0}\eta^{j_0}|E\cap W|+\gamma_E|{u_W}|,
 \label{eq:e-local-contraction}
\end{aligned}
\end{equation}
where $\gamma_E=\frac{2(c_S+2)}{\beta_0d_A}$ and we used $|\sigma(E|_W)+{u_W}|\le d_B|E\cap W|+|{u_W}|$. Substituting Eq.~\eqref{eq:e-local-inputs} and taking the maximum over $K$ bounds the closeness weight in each CSS sector by
\begin{equation}
 \|{E_{\mathrm{res}}}\|_\ell^{G_D}\le\left(\frac{10}{r\beta_0}\eta^{j_0}b+4\gamma_Eqv\right)\ell.
 \label{eq:e-closeness-contraction}
\end{equation}

Finally, combining the residual representatives ${E_{\mathrm{res}}}$ from the $X$ and $Z$ sectors gives a Pauli operator ${\widetilde E_{\mathrm{res}}}$ with syndrome $s'=s_{\mathrm{out}}+\sigma(C(y))$ and closeness weight $\|{\widetilde E_{\mathrm{res}}}\|_\ell^{G_D}\le\bigl(\frac{20}{r\beta_0}\eta^{j_0}b+8\gamma_Eqv\bigr)\ell$. Choosing $j_0=O(1)$ large enough and $q\in(0,1)$ small enough that $\frac{20}{r\beta_0}\eta^{j_0}b+8\gamma_Eqv\le c_0:=\frac{c}{3+4c}$, Lemma~\ref{lem:sparsification} yields
\begin{equation}
 \|M(s_{\mathrm{out}}+\sigma(C(y)))\|_\ell^{G_D}
 \le\frac{3c_0}{1-4c_0}\ell=c\ell.\qedhere
 \label{eq:e-minimum-closeness}
\end{equation}
\end{proof}

To complete the proof of Eq.~\eqref{eq:expander-main} in Theorem~\ref{thm:three} for the logical channel $\mathcal L_T^E$, note that each of the $\chi j_0=O(1)$ parallel steps reads and updates only checks and qubits within $O(1)$ distance in $G_D$, and on zero syndrome $y=0$ no nonempty candidate flip satisfies Eq.~\eqref{eq:ssf-gain}, so $C(0)=I$. Given the resulting locality constants ${R_{\mathrm{dec}}},L$ in Lemmas~\ref{lem:local-command-propagation} and \ref{lem:local-graph}, choose $a,b,c\in(0,1)$ satisfying Eqs.~\eqref{eq:sparse-radii} and \eqref{eq:local-radius} (using $\ell<d$) as well as $(2+\frac{4}{r\beta})b\le\frac1{20}$, and choose $j_0$ and $q$ as in Proposition~\ref{prop:expander-density}. Then Proposition~\ref{prop:expander-density} verifies Eq.~\eqref{eq:local-closeness-contract}, and Theorem~\ref{thm:local-transfer} yields constants $C_E,p_*^E>0$ independent of $n$ and $T$ such that Eq.~\eqref{eq:sparse-cptp-result} holds for $0\le p\le p_*^E$. Since $\ell,d=\Theta(\sqrt n)$, both $(p/p_*^E)^{\nu_*\ell/2}$ and $(p/p_*^E)^{\alpha_*d}$ are bounded by $(p/p_*^E)^{c_E\sqrt n}$ for a constant $c_E>0$, establishing Eq.~\eqref{eq:expander-main}.

\subsection{Quantum Tanner codes}
\label{app:tanner-spec}
\label{app:tanner}

Quantum Tanner codes~\cite{LeverrierZemor2022Construction,LeverrierZemor2022Decoding,GuEtAl2024} are defined on a quadripartite left-right Cayley complex built from a finite group $\Gamma$ and two symmetric generating sets $A,B\subseteq\Gamma$ of constant size $\Delta$, whose underlying Cayley graphs are connected Ramanujan graphs. The complex has four vertex classes $V_{ij}=\Gamma\times\{(i,j)\}$ for $i,j\in\{0,1\}$ and $n=|\Gamma|\Delta^2$ squares
\begin{equation}
 q(g,a,b)=\{(g,00),(ag,01),(gb,10),(agb,11)\}
 \qquad(g\in\Gamma,\ a\in A,\ b\in B),
 \label{eq:tanner-square-coordinates}
\end{equation}
which index the $n$ data qubits. The $\Delta^2$ squares incident to any vertex ${\mathsf v}\in V_{ij}$ are naturally identified with $A\times B$. Using local linear codes $C_A\subseteq\F_2^A$ and $C_B\subseteq\F_2^B$ of dimensions $\rho\Delta$ and $(1-\rho)\Delta$ ($\rho\ne1/2$) such that $(C_A,C_B)$ and $(C_A^\perp,C_B^\perp)$ have distance at least $d_r\Delta$ and satisfy $\kappa$ product expansion~\cite{GuEtAl2024}, the $X$ checks are placed at the vertices of $V_{00}\cup V_{11}$ as basis vectors of $C_A\otimes C_B$, and the $Z$ checks at $V_{01}\cup V_{10}$ as basis vectors of $C_A^\perp\otimes C_B^\perp$. The resulting CSS code is qLDPC with check weight $w\le\Delta^2$, qubit degree $v\le 4\Delta^2$, and $m\le 4n$ checks, and its number of logical qubits $k$ and distance $d$ satisfy~\cite{GuEtAl2024}
\begin{equation}
 k\ge(1-2\rho)^2n,\qquad d\ge d_0n,
 \label{eq:tanner-parameters}
\end{equation}
for a constant $d_0>0$ depending only on the local code parameters.

To decode $X$ errors from a measured $Z$ syndrome $y$ (decoding $Z$ errors from the $X$ syndrome is analogous after exchanging $V_{01}\cup V_{10}$ with $V_{00}\cup V_{11}$ and $(C_A,C_B)$ with $(C_A^\perp,C_B^\perp)$), we use the parallel mismatch decomposition decoder of Ref.~\cite{GuEtAl2024} with a constant number of iterations $j_0$. Initially, each vertex ${\mathsf v}\in V_{01}\cup V_{10}$ selects a local error $\widetilde\epsilon_{{\mathsf v}}\in\F_2^{A\times B}$ of minimum weight on its incident squares consistent with its measured $Z$ checks (or $\widetilde\epsilon_{{\mathsf v}}=0$ if the local syndrome is inconsistent), which defines the initial mismatch vector $\widehat Z=\bigoplus_{{\mathsf v}\in V_{01}\cup V_{10}}\widetilde\epsilon_{{\mathsf v}}\in\F_2^n$. Each iteration then visits the four vertex classes $V_{00},V_{01},V_{10},V_{11}$ sequentially in four parallel layers. Because distinct vertices in the same class $V_{ij}$ act on disjoint sets of $\Delta^2$ squares, every vertex ${\mathsf v}\in V_{ij}$ in the current class simultaneously selects a local codeword $x=c+r\in C_A\otimes\F_2^B+\F_2^A\otimes C_B$ of maximum weight supported on its incident squares that reduces the Hamming weight of $\widehat Z$ by at least $|x|/2$:
\begin{equation}
 |\widehat Z|-|\widehat Z+x|\ge\frac{|x|}{2},
 \label{eq:tanner-gain}
\end{equation}
updates $\widehat Z\leftarrow\widehat Z+x$, and adds the column and row components $c,r$ to the correction accumulators $C_j\leftarrow C_j+c$ and $R_i\leftarrow R_i+r$ (initialized to zero). After $j_0$ iterations, the parallel decoder outputs $D_X(y)=\bigoplus_{{\mathsf v}\in V_{01}}\widetilde\epsilon_{{\mathsf v}}+C_1+R_0$ (and similarly $D_Z(y)$ for $Z$ errors), which combine into the Pauli correction $C(y)$. Since each vertex view has constant size $\Delta^2=O(1)$, the initialization, the $4j_0=O(1)$ parallel update layers, and the final readout each act within $O(1)$ distance in $G_D$, requiring $O(1)$ parallel time, $O(n)$ {sequential} time, and $O(n)$ memory per cycle. Moreover, on zero syndrome $y=0$, all $\widetilde\epsilon_{{\mathsf v}}=0$ and no nonzero $x$ satisfies Eq.~\eqref{eq:tanner-gain}, so $C(0)=I$.

Ref.~\cite{GuEtAl2024} establishes that a constant number of iterations of this parallel decoder contracts the reduced weight of the error in each CSS sector:

\begin{proposition}
\label{prop:tanner-cited}
In either CSS sector of the quantum Tanner code family above, let $H$ be the sector check matrix and $D$ the parallel decoder. For every constant $\theta>0$, there exist constants $\alpha,b_{\mathrm{dec}},\gamma>0$ and an iteration count $j_0=O(1)$ independent of $n$ and $T$ such that every data error $e\in\F_2^n$ and measurement error $u$ satisfies
\begin{equation}
 \red e+\alpha|u|\le b_{\mathrm{dec}}n
 \quad\Longrightarrow\quad
 \red{e+D(He+u)}\le\theta\red e+\gamma|u|.
 \label{eq:tanner-contract}
\end{equation}
\end{proposition}
\begin{proof}
By Ref.~\cite{GuEtAl2024}, there exist constants $\alpha,b_{\mathrm{dec}},C_0,\gamma>0$ and $\eta_{\mathrm{dec}}\in(0,1)$ independent of $n$ and $j_0$ such that whenever $\red e+\alpha|u|\le b_{\mathrm{dec}}n$, running $j_0$ iterations of the parallel decoder gives $\red{e+D(He+u)}\le C_0\eta_{\mathrm{dec}}^{j_0}\red e+\gamma|u|$. Choosing $j_0=O(1)$ large enough that $C_0\eta_{\mathrm{dec}}^{j_0}\le\theta$ yields Eq.~\eqref{eq:tanner-contract}.
\end{proof}

Proposition~\ref{prop:tanner-cited} directly verifies Eq.~\eqref{eq:contract} in both CSS sectors. Since the decoder uses a constant number of local update layers and satisfies $C(0)=I$, Eqs.~\eqref{eq:contract} and \eqref{eq:linear-residual-contraction} together with Theorem~\ref{thm:local-transfer} yield constants $C_T,c_T,p_*^T>0$ independent of $n$ and $T$ such that the logical channel $\mathcal L_T^T$ satisfies Eq.~\eqref{eq:tanner-main} of Theorem~\ref{thm:three} for all $0\le p\le p_*^T$.

\subsection{Quantum locally testable codes}
\label{app:qltc-spec}
\label{app:qltc}

Asymptotically good quantum locally testable codes (qLTCs) have recently been constructed on high-dimensional cubical complexes using product-expanding local codes~\cite{GayJeronimo2026,bafna2026goodquantumlocallytestable,chen2026cubicalsheafcomplexesconstant}. Good qLTCs can also be obtained from suitable lossless cubical complexes, assuming such complexes exist~\cite{CohenEtAl2026}. Here we consider the CSS qLTC family and parallel local decoder of Ref.~\cite{HanLiu2026}. In terms of the degree-$j$ cochain and chain spaces $C^j$ and $C_j$ of the underlying cubical complex, the two CSS sectors are governed by
\begin{equation}
 \begin{aligned}
 C^1&\xrightarrow{\delta^1}C^2\xrightarrow{\delta^2}C^3,\\
 C_3&\xrightarrow{\partial_3}C_2\xrightarrow{\partial_2}C_1,
 \end{aligned}
 \label{eq:qltc-sector-spaces}
\end{equation}
where one sector has data space $C^2$, syndrome map $\delta^2$, and stabilizer space $\im\delta^1$, and the other has data space $C_2$, syndrome map $\partial_2$, and stabilizer space $\im\partial_3$ (followed by binary conversion and constant-length repetition). The resulting $n$-qubit CSS code is qLDPC with $m=O(n)$ checks of weight $w=O(1)$ and qubit degree $v=O(1)$, constant soundness, and parameters
\begin{equation}
 k=\Theta(n),\qquad d\ge d_0n,
 \label{eq:qltc-parameters}
\end{equation}
for a constant $d_0>0$ independent of $n$.

To decode the cochain sector from a measured syndrome ${y_{\mathrm{res}}}$, the parallel decoder runs for a constant number of iterations $j_0$. Each iteration consists of $O(1)$ parallel layers: in each layer, the decoder acts simultaneously on a collection of local face neighborhoods with disjoint syndrome supports, selecting on each neighborhood a local cochain ${\omega}$ of maximum syndrome weight $|\delta^2{\omega}|$ that reduces the syndrome weight by at least half of $|\delta^2{\omega}|$:
\begin{equation}
 |{y_{\mathrm{res}}}|-|{y_{\mathrm{res}}}+\delta^2{\omega}|\ge\frac12|\delta^2{\omega}|>0,
 \label{eq:qltc-gain}
\end{equation}
and updating ${y_{\mathrm{res}}}\leftarrow{y_{\mathrm{res}}}+\delta^2{\omega}$. To decode the chain sector, a constant-depth local reduction maps the degree-2 chain syndrome problem to a degree-4 cochain decoding problem, applies $j_0$ iterations of the parallel cochain decoder above, and locally reconstructs the physical correction. Because every local face neighborhood and coefficient block has $O(1)$ size and there are $O(n)$ such neighborhoods, both sector decoders execute $O(1)$ parallel local update layers of $O(1)$ diameter in $G_D$, requiring $O(1)$ parallel time, $O(n)$ {sequential} time, and $O(n)$ memory per cycle. On zero syndrome $y=0$, no nonzero local cochain satisfies Eq.~\eqref{eq:qltc-gain} and the local reduction and reconstruction maps output zero, so $C(0)=I$.

Running a constant number of iterations of this parallel local decoder contracts the reduced weight of the error in each CSS sector:

\begin{proposition}
\label{prop:qltc-cited}
In either CSS sector of the good qLTC family above, let $H$ be the sector check matrix and $D$ the parallel local decoder. For every constant $\theta>0$, there exist constants $\alpha,b_{\mathrm{dec}},\gamma>0$ and an iteration count $j_0=O(1)$ independent of $n$ and $T$ such that every data error $e\in\F_2^n$ and measurement error $u$ satisfies
\begin{equation}
 \red e+\alpha|u|\le b_{\mathrm{dec}}n
 \quad\Longrightarrow\quad
 \red{e+D(He+u)}\le\theta\red e+\gamma|u|.
 \label{eq:qltc-contract}
\end{equation}
\end{proposition}
\begin{proof}
As shown in Ref.~\cite{HanLiu2026}, each iteration of the parallel cochain decoder reduces the syndrome weight of a small error by a constant factor up to the measurement error, while the local reduction, reconstruction, and repetition maps change reduced weights and error supports by at most constant factors. Consequently, there exist constants $\alpha,b_{\mathrm{dec}},C_0,\gamma>0$ and $\eta_{\mathrm{dec}}\in(0,1)$ independent of $n$ and $j_0$ such that whenever $\red e+\alpha|u|\le b_{\mathrm{dec}}n$, running $j_0$ iterations yields $\red{e+D(He+u)}\le C_0\eta_{\mathrm{dec}}^{j_0}\red e+\gamma|u|$. Choosing $j_0=O(1)$ large enough that $C_0\eta_{\mathrm{dec}}^{j_0}\le\theta$ gives Eq.~\eqref{eq:qltc-contract}.
\end{proof}

Proposition~\ref{prop:qltc-cited} directly verifies Eq.~\eqref{eq:contract} in both CSS sectors. Since the decoder uses a constant number of local update layers and satisfies $C(0)=I$, Eqs.~\eqref{eq:contract} and \eqref{eq:linear-residual-contraction} together with Theorem~\ref{thm:local-transfer} at scale $\ell=n$ yield constants $C_Q,c_Q,p_*^Q>0$ independent of $n$ and $T$ such that the logical channel $\mathcal L_T^Q$ satisfies Eq.~\eqref{eq:qltc-main} of Theorem~\ref{thm:three} for all $0\le p\le p_*^Q$.

\section{Proof of Proposition~\ref{prop:sparse-criterion}}
\label{app:criterion-proof}

In this appendix, we prove Proposition~\ref{prop:sparse-criterion}. By Lemma~\ref{lem:composition}, it suffices to bound the escape error $r_j(p)$ and logical error $\delta_j(p)$ of each QEC cycle in Eq.~\eqref{eq:separate-cycle-bounds}. In Appendix~\ref{app:resummation}, following Ref.~\cite{Han2026}, we first bound channel sums in which a subset $A$ of circuit locations carries fault maps $\Delta_\lambda$ and a disjoint subset $Z$ carries ideal maps $\mathcal G_\lambda$, while all remaining locations are resummed into the actual CPTP maps $\widetilde{\mathcal G}_\lambda$ before taking the diamond norm (Lemma~\ref{lem:resummation}). In Appendix~\ref{app:leakage}, we combine this resummation bound with Condition~1 of Proposition~\ref{prop:sparse-criterion} to bound the escape error $r_j(p)$ (Lemma~\ref{lem:escape}). In Appendix~\ref{app:components}, we combine Condition~2 of Proposition~\ref{prop:sparse-criterion} with the interpolation over connected components of Ref.~\cite{Han2026} to bound the logical error $\delta_j(p)$ (Lemma~\ref{lem:components}) and complete the proof of Proposition~\ref{prop:sparse-criterion}.

\subsection{Resummation of unrestricted locations}
\label{app:resummation}

Recall the channel expansion $\mathcal A_j^{{Y}}=\sum_{F\subseteq\Lambda}\mathcal W_F^{{Y}}$ and $\mathcal A_j=\sum_{F\subseteq\Lambda}\mathcal W_F$ in Eq.~\eqref{eq:channel-expansion}, where each location $\lambda\in F$ carries the fault map $\Delta_\lambda=\widetilde{\mathcal G}_\lambda-\mathcal G_\lambda$ and each location $\lambda\notin F$ carries the ideal map $\mathcal G_\lambda$. Rather than bounding individual terms $\mathcal W_F^{{Y}}$, the following lemma sums over all unrestricted locations outside $A\cup Z$ to reconstruct the actual CPTP maps $\widetilde{\mathcal G}_\lambda$ before taking the diamond norm~\cite{Han2026}.

\begin{lemma}
\label{lem:resummation}
For disjoint subsets $A,Z\subseteq\Lambda$, define the constrained sums
\begin{equation}
 \mathcal W^{{Y}}(A,Z):=
 \sum_{A\subseteq F\subseteq\Lambda\setminus Z}\mathcal W_F^{{Y}},
 \qquad
 \mathcal W(A,Z):=
 \sum_{A\subseteq F\subseteq\Lambda\setminus Z}\mathcal W_F.
 \label{eq:constrained-channel-sums}
\end{equation}
Under the local noise bound in Eq.~\eqref{eq:appendix-local-noise}, these maps satisfy
\begin{equation}
 \max\left\{\norm{\mathcal W^{{Y}}(A,Z)}_\diamond,
             \norm{\mathcal W(A,Z)}_\diamond\right\}
 \le(2p)^{|A|}.
 \label{eq:typed-cylinder}
\end{equation}
\end{lemma}
\begin{proof}
At each location $\lambda\notin A\cup Z$, summing over whether $\lambda$ belongs to $F$ replaces $\mathcal G_\lambda$ and $\Delta_\lambda$ by $\mathcal G_\lambda+\Delta_\lambda=\widetilde{\mathcal G}_\lambda$. By multilinearity of composition,
\begin{equation}
 \begin{aligned}
 \mathcal W^{{Y}}(A,Z)
 &=\mathcal G_{\lambda_{|\Lambda|}}^{A,Z}\circ\cdots\circ
   \mathcal G_{\lambda_1}^{A,Z},\\
 \mathcal G_\lambda^{A,Z}
 &=\begin{cases}
  \Delta_\lambda,&\lambda\in A,\\
  \mathcal G_\lambda,&\lambda\in Z,\\
  \widetilde{\mathcal G}_\lambda,&\lambda\notin A\cup Z.
 \end{cases}
 \end{aligned}
 \label{eq:completed-cylinder-definition}
\end{equation}
By Eq.~\eqref{eq:appendix-local-noise}, $\norm{\Delta_\lambda}_\diamond=\norm{\widetilde{\mathcal G}_\lambda-\mathcal G_\lambda}_\diamond\le2p$ for every $\lambda\in A$, while every map $\mathcal G_\lambda$ or $\widetilde{\mathcal G}_\lambda$ outside $A$ is CPTP and therefore has diamond norm $1$. At physical correction locations, although the target Pauli operation $C(y)$ depends on the classical measurement record $y\in\F_2^m$, the record register is diagonal in the classical basis $\{|y\rangle\langle y|\}$, and the trace norm of an operator block diagonal in $\{|y\rangle\langle y|\}$ equals the sum of the trace norms of its blocks. Since each conditional single-qubit map satisfies Eq.~\eqref{eq:appendix-local-noise} for every $y$, its fault map also has diamond norm at most $2p$. Submultiplicativity of the diamond norm and contractivity under $\Tr_{{Y}}$ therefore give
\begin{equation}
 \norm{\mathcal W(A,Z)}_\diamond
 \le\norm{\mathcal W^{{Y}}(A,Z)}_\diamond
 \le\prod_{\lambda\in A}\norm{\Delta_\lambda}_\diamond
 \le(2p)^{|A|}.\qedhere
 \label{eq:resummation-product-bound}
\end{equation}
\end{proof}

In Appendix~\ref{app:leakage}, it will be convenient to separate the ideal Pauli correction $C(y)$ from the noise in its physical implementation. Let $\widetilde{\mathcal C}_{i,P}$ denote the noisy single-qubit CPTP implementation of $P\in\{I,X,Y,Z\}$ on data qubit $i$. Writing
\begin{equation}
 \widetilde{\mathcal C}_{i,P}
   =\Phi_{i,P}\circ\Ad_P,
 \qquad
 \Phi_{i,P}=\widetilde{\mathcal C}_{i,P}\circ\Ad_{P^\dagger},
 \qquad
 \norm{\Phi_{i,P}-\id}_\diamond\le2p,
 \label{eq:correction-factorization}
\end{equation}
each $\Phi_{i,P}$ is a CPTP noise channel acting after the ideal Pauli operation $\Ad_P$. Since single-qubit operations on distinct qubits commute, a complete QEC cycle factors as
\begin{equation}
 \mathcal A_j=\Tr_{{Y}}\circ\mathcal N_{\mathrm{cor}}\circ
             \mathcal C\circ
             \mathcal E_{\mathrm{ext}},
 \label{eq:cycle-factorization}
\end{equation}
where $\mathcal E_{\mathrm{ext}}$ is the noisy extraction channel (including the classical record ${Y}$), $\mathcal C$ applies the ideal correction $C(y)$ conditioned on $y$, and $\mathcal N_{\mathrm{cor}}$ applies the product of the single-qubit noise channels $\Phi_{i,C(y)_i}$ conditioned on $y$. Because $\widetilde{\mathcal C}_{i,P}-\Ad_P=(\Phi_{i,P}-\id)\circ\Ad_P$, the resummation bound in Lemma~\ref{lem:resummation} applies in the same way to the extraction channel $\mathcal E_{\mathrm{ext}}$ and to the channel $\mathcal N_{\mathrm{cor}}$.

\subsection{Bounding the escape error}
\label{app:leakage}

Under the factorization $\mathcal A_j=\Tr_{{Y}}\circ\mathcal N_{\mathrm{cor}}\circ\mathcal C\circ\mathcal E_{\mathrm{ext}}$ in Eq.~\eqref{eq:cycle-factorization}, an input state in $P_a$ can leave $P_a$ at the end of cycle $j$ only through three mechanisms: (i) faults during syndrome extraction take the data out of $P_b$; (ii) the extracted data lies in $P_b$, but the syndrome error $u=y+s_{\mathrm{out}}$ satisfies $\|u\|_{v\ell}^{G_S}>qv\ell$; or (iii) the extracted state satisfies both $\|M(s_{\mathrm{out}})\|_\ell^{G_D}\le b\ell$ and $\|u\|_{v\ell}^{G_S}\le qv\ell$, so the ideal correction $C(y)$ maps it into $P_c$ by Condition~1, after which faults in $\mathcal N_{\mathrm{cor}}$ take the data out of $P_a$. In this subsection, we first track how circuit faults in $F\subseteq\Lambda$ propagate to data qubits and classical record bits (Lemma~\ref{lem:circuit-propagation}), then bound the data transitions $P_a\to I-P_b$ and $P_c\to I-P_a$ (Lemma~\ref{lem:sparse-transition}) and the syndrome error event $\|u\|_{v\ell}^{G_S}>qv\ell$ (Lemma~\ref{lem:parity}), and finally combine them to bound the escape error $r_j(p)$ (Lemma~\ref{lem:escape}).

\begin{lemma}
\label{lem:circuit-propagation}
The forward lightcones $Q_\lambda$ defined in Eqs.~\eqref{eq:physical-cones} and \eqref{eq:physical-supports} satisfy Eq.~\eqref{eq:footprint-geometry}. Moreover, for every fault set $F\subseteq\Lambda$, the operator $\mathcal W_F^{{Y}}(X)$ can be expanded as a finite linear combination of terms of the form
\begin{equation}
 \bigl(E_{\mathrm{cor}}C(y)E_{\mathrm{ext}}\Pi_s\bigr)X
 \bigl(E'_{\mathrm{cor}}C(y)E'_{\mathrm{ext}}\Pi_{s'}\bigr)^\dagger
 \otimes|y\rangle\langle y|,
 \label{eq:propagated-record-summand}
\end{equation}
where the Pauli operators $E_{\mathrm{ext}},E'_{\mathrm{ext}}$ and $E_{\mathrm{cor}},E'_{\mathrm{cor}}$ satisfy
\begin{equation}
 \supp E_{\mathrm{ext}},\,\supp E'_{\mathrm{ext}}\subseteq Q_{F\cap\Lambda_{\mathrm{ext}}}^D,
 \qquad
 \supp E_{\mathrm{cor}},\,\supp E'_{\mathrm{cor}}\subseteq Q_{F\cap\Lambda_{\mathrm{cor}}}^D,
 \label{eq:footprint-support}
\end{equation}
the ideal syndromes on the two sides are $s_{\mathrm{out}}=s+\sigma(E_{\mathrm{ext}})$ and $s'_{\mathrm{out}}=s'+\sigma(E'_{\mathrm{ext}})$, and the measured record $y\in\F_2^m$ satisfies $\supp(y+s),\,\supp(y+s')\subseteq Q_F^{{Y}}$.
\end{lemma}
\begin{proof}
In the extraction circuit of depth $h$, each location has at most two output wires and each subsequent layer at most doubles the number of reached wires, so $|Q_\lambda^D|\le|Q_\lambda|\le 2^{h+1}=:B\le K_0$ for $\lambda\in\Lambda_{\mathrm{ext}}$, while $|Q_\lambda|=1$ for $\lambda\in\Lambda_{\mathrm{cor}}$. Any data qubits reached through a common ancilla belong to the same check support, which is a clique in $G_D$, so $G_D[Q_\lambda^D]$ is connected whenever nonempty and $G[Q_\lambda]$ is connected. Conversely, each vertex $x\in V(G)$ can be reached only from locations in its backward lightcone of depth at most $h+1$, which contains at most $(h+1)B+1=:J_0$ locations. This proves Eq.~\eqref{eq:footprint-geometry}.

To obtain Eq.~\eqref{eq:propagated-record-summand}, expand each fault map $\Delta_\lambda$ ($\lambda\in F$) in the Pauli operator basis on its input and output qubits (treating each classical outcome $y_a$ separately at measurement locations). Commuting the resulting Pauli operators forward through the ideal Clifford gates of the extraction circuit confines their data supports to $Q_{F\cap\Lambda_{\mathrm{ext}}}^D$ and flips the measured ancilla outcomes only on $Q_F^{{Y}}$. Since ideal extraction on input sector $\Pi_s$ yields record $y=s$ and leaves the data in sector $s$, the propagated extraction faults shift the record to $y=s+\mu$ with $\supp\mu\subseteq Q_F^{{Y}}$ and the ideal syndrome to $s_{\mathrm{out}}=s+\sigma(E_{\mathrm{ext}})$ on the left, and similarly $y=s'+\mu'$ and $s'_{\mathrm{out}}=s'+\sigma(E'_{\mathrm{ext}})$ on the right. Finally, under Eq.~\eqref{eq:correction-factorization}, each fault map $\Phi_{i,P}-\id$ at a correction location $\lambda\in F\cap\Lambda_{\mathrm{cor}}$ acts after $\Ad_P$ on qubit $i$, producing Pauli operators $E_{\mathrm{cor}},E'_{\mathrm{cor}}$ supported in $Q_{F\cap\Lambda_{\mathrm{cor}}}^D$.
\end{proof}

We next bound the probability that propagated data faults carry the state from $P_a$ to $I-P_b$ during extraction (or from $P_c$ to $I-P_a$ during correction). Using the margin $\vartheta=\frac{b}{3+4b}-a>0$ from Lemma~\ref{lem:sparsification}, any such transition requires a number of fault locations proportional to $\ell$ near a connected region where the closeness weight exceeds $b\ell$; resumming all exterior locations via Lemma~\ref{lem:resummation} before taking the diamond norm then yields exponential suppression in $\ell$.

\begin{lemma}
\label{lem:sparse-transition}
Consider a noisy circuit channel $\widetilde{\mathcal W}=\sum_{F\subseteq\Lambda}\mathcal W_F^{{Y}}$ whose ideal map preserves each syndrome sector $\Pi_s$ and whose local maps satisfy $\norm{\widetilde{\mathcal G}_\lambda-\mathcal G_\lambda}_\diamond\le2p$. Suppose each location $\lambda$ has a data support $Q_\lambda^D\subseteq V(G_D)$ of size at most $B'>0$ that is connected whenever nonempty, each data qubit belongs to at most $J'$ such supports, and each term $\mathcal W_F^{{Y}}$ expands into summands that shift the left and right input syndromes $s,s'$ to $s+\sigma(A_F)$ and $s'+\sigma(A'_F)$ with $\supp A_F,\supp A'_F\subseteq Q_F^D$. For an integer $\ell\ge1$ and $0\le a<b<1$, set
\begin{equation}
 \vartheta=\frac{b}{3+4b}-a>0,\quad
 z=\max\{2,\Delta(G_D)\},\quad
 x=2^{J'+3}z^2(2p)^{2\vartheta/B'},\quad
 k_b=\lfloor b\ell\rfloor+1.
\end{equation}
If $x<1$, then
\begin{equation}
 \norm{\Ad_{I-P_b}\circ\widetilde{\mathcal W}\circ\Ad_{P_a}}_\diamond
 \le \frac{n}{z^2}(2p)^{\vartheta\ell/B'}
             \frac{x^{k_b}}{1-x}.
 \label{eq:sparse-transition}
\end{equation}
\end{lemma}
\begin{proof}
For each syndrome ${\tilde s}$ in $I-P_b$, we have $\|M({\tilde s})\|_\ell^{G_D}>b\ell$, so we can fix a connected witness $K({\tilde s})\subseteq V(G_D)$ with $1\le|K({\tilde s})|\le\ell$ and $|\supp M({\tilde s})\cap K({\tilde s})|>b\ell$. Consider any nonzero contribution to $\mathcal W_F^{{Y}}$ with left input syndrome $s$ in $P_a$ and left output syndrome ${\tilde s}=s+\sigma(A_F)$ in $I-P_b$, and let $K_*$ be the connected component containing $K=K({\tilde s})$ in the subgraph of $G_D$ induced by
\begin{equation}
 \supp M(s)\cup\supp M({\tilde s})\cup Q_F^D\cup K.
 \label{eq:sparse-witness-carrier}
\end{equation}
Write $\Lambda_S=\{\lambda:Q_\lambda^D\cap S\ne\varnothing\}$ for $S\subseteq V(G_D)$, and set $A=F\cap\Lambda_{K_*}$. Since $G_D[Q_\lambda^D]$ is connected, every $\lambda\in A$ satisfies $Q_\lambda^D\subseteq K_*$, so $Q_F^D\cap K_*=Q_A^D$. Put
\begin{equation}
 k=|K_*|,\quad
 e_0=|\supp M(s)\cap K_*|,\quad
 f_0=|\supp M({\tilde s})\cap K_*|,\quad
 s_0=|Q_A^D|.
\end{equation}
Because $M({\tilde s})A_FM(s)$ has zero syndrome and no check can meet both $K_*$ and its complement in Eq.~\eqref{eq:sparse-witness-carrier}, the restriction $(M({\tilde s})A_FM(s))|_{K_*}$ also has zero syndrome. Replacing $M({\tilde s})|_{K_*}$ by $(A_FM(s))|_{K_*}$ preserves the syndrome of $M({\tilde s})$, so minimality of $|M({\tilde s})|$ gives $f_0\le e_0+s_0=:u_0$. Using Eq.~\eqref{eq:sparse-witness-carrier} and the covering bound~\eqref{eq:closeness-cover} on $K_*$ for $\|M(s)\|_\ell^{G_D}\le a\ell$, we have
\begin{equation}
 k\le |K|+e_0+f_0+s_0\le\ell+2u_0,\qquad
 e_0\le a(2k+\ell),\qquad u_0\ge f_0>b\ell.
 \label{eq:sparse-charge-ingredients}
\end{equation}
Consequently $2k+\ell\le 3\ell+4u_0<(3/b+4)u_0$, which gives $u_0>\frac{b}{3+4b}(2k+\ell)$ and hence $s_0=u_0-e_0>\vartheta(2k+\ell)$. Since each location in $A$ has $|Q_\lambda^D|\le B'$, we obtain $k\ge|K|\ge k_b$ and
\begin{equation}
 |A|\ge\frac{s_0}{B'}>\frac{\vartheta}{B'}(2k+\ell).
 \label{eq:sparse-mark-charge}
\end{equation}

To resum the locations outside $K_*$, we index the decomposition by tuples $\tau=(K_*,K,E_*,H_*,A)$, where $K_*\subseteq V(G_D)$ is connected of size $k\ge k_b$, $K\subseteq K_*$ is connected with $1\le|K|\le\ell$, $E_*,H_*\subseteq K_*$, and $A\subseteq\Lambda_{K_*}$ satisfies $Q_A^D\subseteq K_*$, $K_*=K\cup E_*\cup H_*\cup Q_A^D$, and Eq.~\eqref{eq:sparse-mark-charge}. Let $\partial K_*$ denote the vertices in $V(G_D)\setminus K_*$ adjacent to $K_*$. Let $P_\tau$ be the sum of $\Pi_s$ over $s$ in $P_a$ with $\supp M(s)\cap K_*=E_*$ and $\supp M(s)\cap\partial K_*=\varnothing$, and let $Q_\tau$ be the sum of $\Pi_{{\tilde s}}$ over ${\tilde s}$ in $I-P_b$ with $K({\tilde s})=K$, $\supp M({\tilde s})\cap K_*=H_*$, and $\supp M({\tilde s})\cap\partial K_*=\varnothing$. Setting
\begin{equation}
 Z_\tau=\Lambda_{K_*\cup\partial K_*}\setminus A,\qquad
 \mathcal S_\tau(\Phi)(X)
       =Q_\tau\Phi(P_\tau XP_a)(I-P_b),
 \label{eq:sparse-left-selector}
\end{equation}
each nonzero left transition $(s,{\tilde s})$ in $\mathcal W_F^{{Y}}$ belongs to a unique tuple $\tau$ with $A\subseteq F\subseteq\Lambda\setminus Z_\tau$. Summing over $F$ for each $\tau$ first reconstructs $\mathcal W^{{Y}}(A,Z_\tau)$:
\begin{equation}
 \Ad_{I-P_b}\circ\widetilde{\mathcal W}\circ\Ad_{P_a}
 =\sum_\tau \mathcal S_\tau\bigl(\mathcal W^{{Y}}(A,Z_\tau)\bigr).
 \label{eq:sparse-cylinder-partition}
\end{equation}
Since $P_\tau,Q_\tau,P_a,I-P_b$ are orthogonal projections, $\norm{\mathcal S_\tau(\Phi)}_\diamond\le\norm{\Phi}_\diamond$, so Lemma~\ref{lem:resummation} gives $\norm{\mathcal S_\tau(\mathcal W^{{Y}}(A,Z_\tau))}_\diamond\le(2p)^{|A|}$. For each $k\ge k_b$, encoding a spanning tree of $K_*$ by a depth-first walk gives at most $nz^{2(k-1)}$ connected sets $K_*$ of size $k$, and for each $K_*$ there are at most $2^k$ choices of $K$, $4^k$ choices of $(E_*,H_*)$, and $2^{J'k}$ choices of $A\subseteq\Lambda_{K_*}$. Summing over $k\ge k_b$ with Eq.~\eqref{eq:sparse-mark-charge} therefore yields
\begin{equation}
 \norm{\Ad_{I-P_b}\circ\widetilde{\mathcal W}\circ\Ad_{P_a}}_\diamond
 \le\sum_{k\ge k_b}nz^{2(k-1)}2^{(J'+3)k}(2p)^{\vartheta(2k+\ell)/B'}
 =\frac{n}{z^2}(2p)^{\vartheta\ell/B'}\frac{x^{k_b}}{1-x}.\qedhere
 \label{eq:sparse-cylinder-norm}
\end{equation}
\end{proof}

Even when the extracted data state remains in $P_b$, extraction faults can cause the measured record $y$ to differ from the ideal syndrome $s_{\mathrm{out}}$. To bound the probability that $u=y+s_{\mathrm{out}}$ violates $\|u\|_{v\ell}^{G_S}\le qv\ell$, let $V_{\mathrm{ext}}$ be a Stinespring isometry for the noisy extraction channel $\mathcal E_{\mathrm{ext}}$ obtained by composing Stinespring isometries of its local CPTP maps with independent environment registers. For each check $i\in\{1,\ldots,m\}$, let $Z_{{Y_i}}$ act on the $i$th classical record bit by $Z_{{Y_i}}|y\rangle=(-1)^{y_i}|y\rangle$, and define the commuting projectors
\begin{equation}
 D_i=\frac{I-S_i\otimes Z_{{Y_i}}}{2},
\end{equation}
acting as the identity on the dilation environments. On a state with ideal syndrome $s_{\mathrm{out}}$ and classical record $y$, the projector $D_i$ has eigenvalue $u_i=(y+s_{\mathrm{out}})_i\in\{0,1\}$.

\begin{lemma}
\label{lem:parity}
With the backward lightcone constants $\nu_S,\chi_S$ in Eq.~\eqref{eq:parity-cone-constants}, set $\delta=\min\{1,2\nu_Sp\}$ and $p_0=\delta^{1/\chi_S}$. Then every subset of checks $S\subseteq\{1,\ldots,m\}$ satisfies
\begin{equation}
 V_{\mathrm{ext}}^\dagger\left(\prod_{i\in S}D_i\right)V_{\mathrm{ext}}
 \le p_0^{|S|}I.
 \label{eq:parity-operator}
\end{equation}
Consequently, if $D_{\mathrm{bad}}$ denotes the projector onto states with $\|y+s_{\mathrm{out}}\|_{v\ell}^{G_S}>qv\ell$, then for $z_S=\max\{2,\Delta(G_S)\}$ and $x_S=2z_S^2p_0^q<1$,
\begin{equation}
 V_{\mathrm{ext}}^\dagger D_{\mathrm{bad}}V_{\mathrm{ext}}
 \le m x_S^{v\ell}I.
 \label{eq:parity-tail}
\end{equation}
\end{lemma}
\begin{proof}
For any channel $\mathcal E$, write $\mathcal E^\dagger$ for its Hilbert--Schmidt adjoint defined by $\Tr[O\mathcal E(\rho)]=\Tr[\mathcal E^\dagger(O)\rho]$. When $D_i$ is pulled backward through the extraction circuit, every location outside the backward lightcone of check $i$ acts on an identity tensor factor and cancels by trace preservation. Let $\mathcal E_i$ and $\mathcal E_i^0$ denote the noisy and ideal CPTP channels on the backward lightcone of check $i$ (which contains at most $\nu_S$ locations). Since the ideal extraction circuit produces $y_i=(s_{\mathrm{out}})_i$, we have $(\mathcal E_i^0)^\dagger(D_i)=0$, while $\norm{\mathcal E_i-\mathcal E_i^0}_\diamond\le2\nu_Sp$ and $D_i\le I$, so
\begin{equation}
 0\le\mathcal E_i^\dagger(D_i)\le\min\{1,2\nu_Sp\}I=\delta I.
\end{equation}

For a subset $S\subseteq\{1,\ldots,m\}$, each check's backward lightcone intersects at most $\chi_S$ backward lightcones of checks in $S$ {(including itself)}, so a greedy selection yields a subset $I_S\subseteq S$ of size $|I_S|\ge|S|/\chi_S$ whose backward lightcones are pairwise disjoint. Since the projectors $D_i$ commute and satisfy $D_i\le I$, we have $\prod_{i\in S}D_i\le\prod_{i\in I_S}D_i$. Because the backward lightcones of $i\in I_S$ act on disjoint circuit locations, ancillas, and input qubits, their pulled-back operators factorize across the disjoint supports:
\begin{equation}
 V_{\mathrm{ext}}^\dagger
   \left(\prod_{i\in S}D_i\right)V_{\mathrm{ext}}
 \le\left(\bigotimes_{i\in I_S}\mathcal E_i^\dagger(D_i)\right)
       \otimes I_{\mathrm{rest}}
 \le\delta^{|I_S|}I\le p_0^{|S|}I,
\end{equation}
proving Eq.~\eqref{eq:parity-operator}.

By Eq.~\eqref{eq:closeness-weight}, any configuration with $\|u\|_{v\ell}^{G_S}>qv\ell$ has a connected subset $K\subseteq V(G_S)$ of size $1\le k=|K|\le v\ell$ containing a subset $A\subseteq K$ of $k_0=\lfloor qv\ell\rfloor+1$ checks with $u_i=1$. Since there are at most $mz_S^{2(k-1)}$ connected subsets $K\subseteq V(G_S)$ of size $k$ and at most $2^k$ subsets $A\subseteq K$, summing Eq.~\eqref{eq:parity-operator} over all such pairs $(K,A)$ and using $k_0>qv\ell$ gives
\begin{equation}
 V_{\mathrm{ext}}^\dagger D_{\mathrm{bad}}V_{\mathrm{ext}}
 \le\sum_{k=1}^{v\ell}m z_S^{2(k-1)}2^k p_0^{qv\ell}I
 \le m x_S^{v\ell}I.\qedhere
\end{equation}
\end{proof}

We now combine Lemmas~\ref{lem:sparse-transition} and \ref{lem:parity} with Condition~1 of Proposition~\ref{prop:sparse-criterion} to bound the escape error $r_j(p)$ in the diamond norm, which controls both population leakage out of $P_a$ and coherent cross terms between $P_a$ and $I-P_a$.

\begin{lemma}
\label{lem:escape}
Under the assumptions of Proposition~\ref{prop:sparse-criterion}, let $\nu_*=\min\bigl\{\frac{\vartheta_1}{B},\vartheta_2,\frac{qv}{\chi_S}\bigr\}>0$ be as in Eq.~\eqref{eq:noise-exponent}. Then there exist constants $C_r,K_r,p_r>0$, independent of $n,\ell,j,T$ and the local noise channels, such that for every QEC cycle $j$ and $0\le p\le p_r$,
\begin{equation}
 r_j(p)\le\min\left\{2,C_r\sqrt n
          (K_rp^{\nu_*/2})^\ell\right\}.
 \label{eq:escape-p-power}
\end{equation}
\end{lemma}
\begin{proof}
Under the factorization in Eq.~\eqref{eq:cycle-factorization}, define the three population leakage quantities
\begin{equation}
 \begin{aligned}
 e_1&=
  \norm{\Ad_{I-P_b}\circ\mathcal E_{\mathrm{ext}}
                    \circ\Ad_{P_a}}_\diamond,\\
 e_2&=
  \norm{V_{\mathrm{ext}}^\dagger D_{\mathrm{bad}}V_{\mathrm{ext}}},\\
 e_3&=
  \norm{\Ad_{I-P_a}\circ\mathcal N_{\mathrm{cor}}
                    \circ\Ad_{P_c}}_\diamond.
 \end{aligned}
 \label{eq:cycle-population-leakages}
\end{equation}
Applying Lemma~\ref{lem:sparse-transition} to $\mathcal E_{\mathrm{ext}}$ with radii $(a,b)$ and $(B',J')=(B,J_0)$, Lemma~\ref{lem:sparse-transition} to $\mathcal N_{\mathrm{cor}}$ with radii $(c,a)$ and $(B',J')=(1,1)$, and Lemma~\ref{lem:parity} to $e_2$, we can choose $p_r\in(0,1/2]$ small enough that the geometric-series ratios in Lemmas~\ref{lem:sparse-transition} and \ref{lem:parity} are at most $1/2$ for all $0\le p\le p_r$. Using $m\le m_0n$, this gives a constant $C_0>0$ such that
\begin{equation}
 \begin{aligned}
 e_1&\le C_0n
                \bigl((2p)^{\vartheta_1/B}\bigr)^\ell,
 &e_3&\le C_0n
                \bigl((2p)^{\vartheta_2}\bigr)^\ell,
\\
 e_2&\le m_0n
  \left[(2z_S^2)^v(2\nu_Sp)^{qv/\chi_S}\right]^\ell.
 \end{aligned}
 \label{eq:leakage-p-powers}
\end{equation}

For a Stinespring isometry $V_{\mathrm{ext}}$ of $\mathcal E_{\mathrm{ext}}$ restricted to inputs in $P_a$, decompose the output space before $\mathcal C$ into the orthogonal projections $P_b(I-D_{\mathrm{bad}})$ and $(I-P_b)+P_bD_{\mathrm{bad}}$. By Eq.~\eqref{eq:cycle-population-leakages}, the component in $(I-P_b)+P_bD_{\mathrm{bad}}$ has operator norm at most $\sqrt{e_1+e_2}$. On the range of $P_b(I-D_{\mathrm{bad}})$, every joint sector $(s_{\mathrm{out}},y)$ satisfies Eq.~\eqref{eq:criterion-contraction}, so Condition~1 implies $C(y)\Pi_{s_{\mathrm{out}}}C(y)^\dagger=\Pi_{s_{\mathrm{out}}+\sigma(C(y))}\le P_c$; by linearity, $\mathcal C$ maps the entire subspace $P_b(I-D_{\mathrm{bad}})$ into $P_c$. Composing with a Stinespring isometry for $\mathcal N_{\mathrm{cor}}$ and changing coordinates via $U$ yields a Stinespring isometry $V_j$ for $\widehat{\mathcal A}_j\circ\Ad_J$ as in Eq.~\eqref{eq:cycle-stinespring} satisfying
\begin{equation}
 \norm{((I-P)\otimes I_{E_j})V_j}
 \le\sqrt{e_1+e_2}
       +\sqrt{e_3}.
\end{equation}
For any contractions $V,W$, the identity $\Ad_V-\Ad_W=(V-W)(\,\cdot\,)V^\dagger+W(\,\cdot\,)(V-W)^\dagger$ implies $\norm{\Ad_V-\Ad_W}_\diamond\le2\norm{V-W}$. Taking $V=V_j$ and $W=(P\otimes I_{E_j})V_j$ and tracing out $E_j$ gives
\begin{equation}
 \begin{aligned}
 r_j(p)
 &=\norm{(\id-\Ad_P)\circ\widehat{\mathcal A}_j\circ\Ad_J}_\diamond\\
 &\le2\norm{((I-P)\otimes I_{E_j})V_j}
 \le2\left(\sqrt{e_1+e_2}
               +\sqrt{e_3}\right).
 \end{aligned}
 \label{eq:round-leakage}
\end{equation}
Substituting Eq.~\eqref{eq:leakage-p-powers} into Eq.~\eqref{eq:round-leakage} gives Eq.~\eqref{eq:escape-p-power}.
\end{proof} 

\subsection{Bounding the logical error}
\label{app:components}

We now bound the logical error $\delta_j(p)$ within the residual subspace $P_a$ and complete the proof of Proposition~\ref{prop:sparse-criterion}. As shown in Appendix~\ref{app:sparse-transition} (Eqs.~\eqref{eq:syndrome-record-block}--\eqref{eq:component-carrier}), when the input and output syndromes $s,s',{\tilde s,\tilde s'}$ lie in $P_a$, any block of $\mathcal W_F^{{Y}}$ whose support $\mathcal R_F$ in $G_{\mathrm c}$ has only connected components of size less than $d$ acts as the identity on $\cH_L$ and contributes solely to $\id_L\otimes{\mathcal{S}_j}$. Only blocks for which $G_{\mathrm c}[\mathcal R_F]$ has at least one connected component of size at least $d$ contribute to the remainder $\mathcal B_j$.

To bound the sum of all blocks containing a component of size at least $d$, we use the interpolation over connected components from Ref.~\cite{Han2026}. We first state the general interpolation lemma on the graph $G_{\mathrm c}$ and then apply it using Condition~2 of Proposition~\ref{prop:sparse-criterion}.

\begin{lemma}
\label{lem:interpolation}
Let $G_{\mathrm c}$ be a finite graph, let $d\ge1$ be an integer, and let $\widetilde{\mathcal W}_S$ ($S\subseteq V(G_{\mathrm c})$) be linear maps between the same operator spaces. Let $\mathcal C_d$ denote the collection of connected vertex subsets of $G_{\mathrm c}$ of size at least $d$, and call a subfamily $\mathcal J\subseteq\mathcal C_d$ compatible if its sets are pairwise disjoint and no edge of $G_{\mathrm c}$ joins distinct sets in $\mathcal J$. Suppose there exist nonnegative weights $a_K\ge0$ ($K\in\mathcal C_d$) such that for every nonempty compatible family $\mathcal J\subseteq\mathcal C_d$ with union $W=\bigcup_{K\in\mathcal J}K$,
\begin{equation}
 \mathcal W^{[W]}:=
 \sum_{W\subseteq S\subseteq V(G_{\mathrm c})\setminus\partial_{G_{\mathrm c}} W}\widetilde{\mathcal W}_S,
 \qquad
 \norm{\mathcal W^{[W]}}_\diamond
 \le\prod_{K\in\mathcal J}a_K,
 \label{eq:interpolation-family-assumption}
\end{equation}
where $\partial_{G_{\mathrm c}} W$ is the set of vertices in $V(G_{\mathrm c})\setminus W$ adjacent to $W$. Let $\nu_d(S)$ be the number of connected components of $G_{\mathrm c}[S]$ of size at least $d$, and define
\begin{equation}
 \mathcal T(\tau)=\sum_{S\subseteq V(G_{\mathrm c})}
     \tau^{\nu_d(S)}\widetilde{\mathcal W}_S,
 \qquad 0\le\tau\le1,
 \label{eq:component-interpolation}
\end{equation}
with $0^0=1$. Then
\begin{equation}
 \norm{\mathcal T(1)-\mathcal T(0)}_\diamond\le e^\Xi-1,
 \qquad \Xi=\sum_{K\in\mathcal C_d}a_K.
 \label{eq:interpolation-result}
\end{equation}
\end{lemma}
\begin{proof}
Differentiating the polynomial $\mathcal T(\tau)$ with respect to $\tau$ marks one of the $\nu_d(S)$ components $K\in\mathcal C_d$ of $G_{\mathrm c}[S]$. Expanding the factor $\tau=1+(\tau-1)$ for each of the remaining $\nu_d(S)-1$ components of size at least $d$ gives
\begin{equation}
 \begin{aligned}
 \mathcal T'(\tau)
 &=\sum_{\substack{S\subseteq V(G_{\mathrm c})\\\nu_d(S)\ge1}}
       \nu_d(S)\tau^{\nu_d(S)-1}\widetilde{\mathcal W}_S\\
 &=\sum_{K\in\mathcal C_d}\sum_{\mathcal J}
       (\tau-1)^{|\mathcal J|}
       \mathcal W^{[K\cup\bigcup_{K'\in\mathcal J}K']},
 \end{aligned}
 \label{eq:component-interpolation-derivative}
\end{equation}
where $\mathcal J\subseteq\mathcal C_d\setminus\{K\}$ ranges over families for which $\{K\}\cup\mathcal J$ is compatible, and the second equality holds because the sets in $\{K\}\cup\mathcal J$ are connected components of $G_{\mathrm c}[S]$ if and only if their union $W$ satisfies $W\subseteq S\subseteq V(G_{\mathrm c})\setminus\partial_{G_{\mathrm c}}W$. Taking the diamond norm via Eq.~\eqref{eq:interpolation-family-assumption} and relaxing the compatibility constraint on $\mathcal J\subseteq\mathcal C_d\setminus\{K\}$ yields
\begin{equation}
 \norm{\mathcal T'(\tau)}_\diamond
 \le\sum_{K\in\mathcal C_d}a_K
       \prod_{K'\in\mathcal C_d\setminus\{K\}}
          \bigl[1+(1-\tau)a_{K'}\bigr]
 \le\Xi e^{(1-\tau)\Xi}.
 \label{eq:component-interpolation-bound}
\end{equation}
Integrating from $\tau=0$ to $\tau=1$ gives $\norm{\mathcal T(1)-\mathcal T(0)}_\diamond\le\int_0^1\Xi e^{(1-\tau)\Xi}\,d\tau=e^\Xi-1$.
\end{proof}

We now verify the family bound~\eqref{eq:interpolation-family-assumption} using Lemma~\ref{lem:resummation} and Condition~2 of Proposition~\ref{prop:sparse-criterion}. For $K\in\mathcal C_d$, set
\begin{equation}
 \Xi=\sum_{K\in\mathcal C_d}
       \left[2^{J_0+1}(2p)^{\alpha_*}\right]^{|K|}.
 \label{eq:physical-component-weight}
\end{equation}

\begin{lemma}
\label{lem:components}
Suppose the sets $Q_\lambda$ are connected in $G_{\mathrm c}$, each vertex of $G_{\mathrm c}$ belongs to at most $J_0$ sets $Q_\lambda$, and Condition~2 of Proposition~\ref{prop:sparse-criterion} holds with constant $\alpha_*>0$. Let $\mathcal B_{\mathrm{large}}$ be the sum of all blocks of $\mathcal W_F^{{Y}}$ ($F\subseteq\Lambda$) with input and output syndromes $s,s',{\tilde s,\tilde s'}\in\mathcal G$ for which $G_{\mathrm c}[\mathcal R_F]$ has at least one connected component of size at least $d$, after tracing out the classical record ${Y}$. If $2p\le1$ and $\vartheta_{\mathrm c}:=z_{\mathrm c}^2 2^{J_0+1}(2p)^{\alpha_*}<1$, where $z_{\mathrm c}=\max\{2,\Delta(G_{\mathrm c})\}$, then
\begin{equation}
 \norm{\mathcal B_{\mathrm{large}}}_{\diamond}
 \le e^\Xi-1,\qquad
 \Xi\le |V(G_{\mathrm c})|\frac{\vartheta_{\mathrm c}^{d}}{1-\vartheta_{\mathrm c}}.
 \label{eq:component-bound}
\end{equation}
\end{lemma}
\begin{proof}
For each fault set $F\subseteq\Lambda$ and label tuple $\beta=(s,s',{\tilde s,\tilde s'},y)\in\mathcal G^4\times\F_2^m$, write $\mathcal R_F(\beta)$ for the support set in Eq.~\eqref{eq:component-carrier}, and define the block map $\mathcal W_{F,\beta}$ and the grouped sum $\widetilde{\mathcal W}_S$ ($S\subseteq V(G_{\mathrm c})$) by
\begin{equation}
 \begin{aligned}
 \mathcal W_{F,\beta}(X)
 &=\Pi_{{\tilde s}}(I\otimes\langle y|)\,
   \mathcal W_F^{{Y}}(\Pi_sX\Pi_{s'})
   (I\otimes|y\rangle)\Pi_{{\tilde s'}},\\
 \widetilde{\mathcal W}_S
 &=\sum_{\substack{F\subseteq\Lambda,\ \beta\in\mathcal G^4\times\F_2^m\\
                    \mathcal R_F(\beta)=S}}\mathcal W_{F,\beta}.
 \end{aligned}
 \label{eq:component-support-grouping}
\end{equation}
Then $\mathcal B_{\mathrm{large}}=\mathcal T(1)-\mathcal T(0)$ for the polynomial $\mathcal T(\tau)$ in Eq.~\eqref{eq:component-interpolation}.

Fix any nonempty compatible family $\mathcal J\subseteq\mathcal C_d$ with union $W=\bigcup_{K\in\mathcal J}K$. The sets in $\mathcal J$ are connected components of $G_{\mathrm c}[\mathcal R_F(\beta)]$ if and only if $W\subseteq\mathcal R_F(\beta)\subseteq V(G_{\mathrm c})\setminus\partial_{G_{\mathrm c}}W$. Writing $\Lambda_X=\{\lambda\in\Lambda:Q_\lambda\cap X\ne\varnothing\}$, any such term has $A:=F\cap\Lambda_W\subseteq\Lambda_W\setminus\Lambda_{\partial_{G_{\mathrm c}}W}$ and $F\cap(\Lambda_{W\cup\partial_{G_{\mathrm c}}W}\setminus A)=\varnothing$; since each $Q_\lambda$ is connected in $G_{\mathrm c}$, every $\lambda\in A$ satisfies $Q_\lambda\subseteq W$, so $Q_F\cap W=Q_A$ and $Q_F\cap\partial_{G_{\mathrm c}}W=\varnothing$.

To enforce the remaining support conditions on $\supp M(r)$ ($r\in\{s,s',{\tilde s,\tilde s'}\}$) and $\supp C(y)$, let $P_{\partial W}=\sum_{\substack{s\in\mathcal G\\\supp M(s)\cap\partial_{G_{\mathrm c}}W=\varnothing}}\Pi_s$ and $Q_{\partial W}=\sum_{\substack{({\tilde s},y)\in\mathcal G\times\F_2^m\\(\supp M({\tilde s})\cup\supp C(y))\cap\partial_{G_{\mathrm c}}W=\varnothing}}\Pi_{{\tilde s}}\otimes|y\rangle\langle y|$, and for each vertex $x\in W\setminus Q_A$, let $P_x=\sum_{\substack{s\in\mathcal G\\x\notin\supp M(s)}}\Pi_s$ and $Q_x=\sum_{\substack{({\tilde s},y)\in\mathcal G\times\F_2^m\\x\notin\supp M({\tilde s})\cup\supp C(y)}}\Pi_{{\tilde s}}\otimes|y\rangle\langle y|$. Define the commuting superoperators
\begin{equation}
 \begin{aligned}
 \mathcal B_W[\Phi]&=\Ad_{Q_{\partial W}}\circ\Phi\circ\Ad_{P_{\partial W}},\\
 \mathcal Q_x[\Phi]&=\Ad_{Q_x}\circ\Phi\circ\Ad_{P_x},\\
 \mathcal S_{W,A}&=\mathcal B_W\circ\mathop{\bigcirc}_{x\in W\setminus Q_A}(I-\mathcal Q_x).
 \end{aligned}
 \label{eq:component-selector}
\end{equation}
Here $\mathcal B_W$ requires $\supp M(r)$ and $\supp C(y)$ to avoid $\partial_{G_{\mathrm c}}W$, while each factor $I-\mathcal Q_x$ requires $x\in W\setminus Q_A$ to belong to at least one of the five supports $\supp M(s),\supp M(s'),\supp M({\tilde s}),\supp M({\tilde s'}),\supp C(y)$. Since $\norm{\mathcal B_W}\le1$ and $\norm{\mathcal Q_x}\le1$ in the induced diamond norm, we have $\norm{\mathcal S_{W,A}}\le 2^{|W\setminus Q_A|}\le 2^{|W|}$. Summing over $F$ for each $A\subseteq\Lambda_W\setminus\Lambda_{\partial_{G_{\mathrm c}}W}$ first reconstructs $\mathcal W^{{Y}}(A,\Lambda_{W\cup\partial_{G_{\mathrm c}}W}\setminus A)$, giving the exact identity
\begin{equation}
 \mathcal W^{[W]}=\Tr_{{Y}}\circ
 \sum_{A\subseteq\Lambda_W\setminus\Lambda_{\partial_{G_{\mathrm c}} W}}
 \mathcal S_{W,A}
 \left[\mathcal W^{{Y}}\bigl(A,\Lambda_{W\cup\partial_{G_{\mathrm c}} W}\setminus A\bigr)\right].
 \label{eq:component-cylinder}
\end{equation}
By Condition~2 of Proposition~\ref{prop:sparse-criterion} (Eq.~\eqref{eq:component-charge}), every nonzero block selected by $\mathcal S_{W,A}$ satisfies $|A|=|F\cap\Lambda_W|\ge\alpha_*|W|$, so all terms with $|A|<\alpha_*|W|$ vanish. For $|A|\ge\alpha_*|W|$, Lemma~\ref{lem:resummation} gives $\norm{\mathcal W^{{Y}}(A,\Lambda_{W\cup\partial_{G_{\mathrm c}}W}\setminus A)}_\diamond\le(2p)^{|A|}\le(2p)^{\alpha_*|W|}$. Since $|\Lambda_W|\le J_0|W|$, there are at most $2^{J_0|W|}$ choices of $A$, and hence
\begin{equation}
 \norm{\mathcal W^{[W]}}_\diamond
 \le 2^{J_0|W|}2^{|W|}(2p)^{\alpha_*|W|}
 =\prod_{K\in\mathcal J}\left[2^{J_0+1}(2p)^{\alpha_*}\right]^{|K|}.
 \label{eq:component-family-bound}
\end{equation}
Applying Lemma~\ref{lem:interpolation} with $a_K=[2^{J_0+1}(2p)^{\alpha_*}]^{|K|}$ yields $\norm{\mathcal B_{\mathrm{large}}}_\diamond\le e^\Xi-1$. Finally, since $G_{\mathrm c}$ has at most $|V(G_{\mathrm c})|z_{\mathrm c}^{2(k-1)}$ connected subsets of size $k$, summing over $k\ge d$ gives $\Xi\le|V(G_{\mathrm c})|\sum_{k\ge d}z_{\mathrm c}^{2(k-1)}[2^{J_0+1}(2p)^{\alpha_*}]^k\le|V(G_{\mathrm c})|\frac{\vartheta_{\mathrm c}^d}{1-\vartheta_{\mathrm c}}$.
\end{proof}

\begin{proof}[Proof of Proposition~\ref{prop:sparse-criterion}]
Condition~1 supplies the hypothesis of Lemma~\ref{lem:escape}, which gives the escape bound in Eq.~\eqref{eq:escape-p-power}. For the logical error bound, as established in Appendix~\ref{app:sparse-transition}, the complementary sum $\mathcal T(0)$ over blocks whose components in $G_{\mathrm c}$ all have size less than $d$ acts as $\id_L\otimes{\mathcal{S}_j}$ on $\cH_L\otimes\cH_{\mathcal G}$. Compressing $\widehat{\mathcal A}_j=\Ad_U\circ\mathcal A_j\circ\Ad_{U^\dagger}$ to the residual subspace via $J=I_L\otimes i$ therefore gives
\begin{equation}
 \mathcal A_{j,\mathrm{res}}=\Ad_{J^\dagger}\circ\widehat{\mathcal A}_j\circ\Ad_J
 =\id_L\otimes{\mathcal{S}_j}+\mathcal B_j,
 \qquad
 \mathcal B_j=\Ad_{J^\dagger U}\circ\mathcal B_{\mathrm{large}}\circ\Ad_{U^\dagger J},
 \label{eq:sparse-round-error}
\end{equation}
with $\norm{\mathcal B_j}_\diamond\le\norm{\mathcal B_{\mathrm{large}}}_\diamond\le e^\Xi-1$. {Set $K=\max\{1,K_r,z_{\mathrm c}^2 2^{J_0+1+\alpha_*}\}$, and choose $\bar p\in(0,p_r]$ small enough that $K\bar p^{\alpha_*}\le\min\{1/2,e^{-2/\zeta}\}$. Then for all $0\le p\le\bar p$, we have $2p\le 1$ and $\vartheta_{\mathrm c}\le Kp^{\alpha_*}\le 1/2$, so with $|V(G_{\mathrm c})|\le C_{\mathrm c}n$ for a constant $C_{\mathrm c}>0$, Lemma~\ref{lem:components} gives}
\begin{equation}
 \Xi\le2C_{\mathrm c}n
 \left[z_{\mathrm c}^2 2^{J_0+1}(2p)^{\alpha_*}\right]^d.
 \label{eq:component-p-power}
\end{equation}
Since $d\ge{\zeta}\log n$, we have $\Xi\le2C_{\mathrm c}n(Kp^{\alpha_*})^d\le2C_{\mathrm c}/n\le1$ for all sufficiently large $n$ and $0\le p\le\bar p$, so Eq.~\eqref{eq:sparse-round-error} yields
\begin{equation}
 \delta_j(p)=\norm{\mathcal B_j}_\diamond\le e^\Xi-1\le2\Xi\le4C_{\mathrm c}n(Kp^{\alpha_*})^d.
 \label{eq:logical-distance-bound}
\end{equation}
Together with Eq.~\eqref{eq:escape-p-power} and $\sqrt n\le n$, this establishes Eqs.~\eqref{eq:separate-cycle-bounds} and \eqref{eq:sparse-one-cycle-p} for a constant $C>0$, and Lemma~\ref{lem:composition} then gives Eq.~\eqref{eq:sparse-cptp-p}. Finally, choosing $p_*\in(0,\bar p]$ such that $Kp_*^{\nu_*/2}\le1$ and $Kp_*^{\alpha_*}\le1$ implies $(Kp^{\nu_*/2})^\ell\le(p/p_*)^{\nu_*\ell/2}$ and $(Kp^{\alpha_*})^d\le(p/p_*)^{\alpha_*d}$ for all $0\le p\le p_*$, proving Eq.~\eqref{eq:sparse-cptp-result}.
\end{proof}

\end{document}